\documentclass[5p,times,twocolumn]{elsarticle}
\usepackage{lineno,hyperref}
\usepackage{subcaption}
\usepackage{tikz}
\usepackage{pgfplotstable}
\usepackage{pgfplots}
\usepackage{multirow}
\usepackage{float}
\usepackage{stfloats}  
\usepackage{textcomp}
\usepackage{amsmath,amsfonts,amssymb,bbm}	
\usepackage{multicol}
\usepackage{algorithm}
\usepackage{algpseudocode}
\usepackage{booktabs}
\usepackage{adjustbox}

\makeatletter
\def\ps@pprintTitle{%
  \let\@oddhead\@empty
  \let\@evenhead\@empty
  \let\@oddfoot\@empty
  \let\@evenfoot\@oddfoot
}
\makeatother

\usepackage{placeins}  

\modulolinenumbers[5]

\definecolor{blood_vessels}{RGB}{189,0,38}

\begin{document}

\begin{frontmatter}

\title{DILITHIUM: Deep Learning with Limited Supervision for the Segmentation of Vessels in High-Resolution 7 Tesla Magnetic Resonance Angiography Using Unsupervised and Weakly Supervised Learning}

\author[1]{Chethan Radhakrishna}

\author[2]{Hendrik Mattern} 
\author[2,4,5]{Oliver Speck} 
\author[1,3,5]{Andreas Nürnberger}
\author[1,3,6]{Soumick Chatterjee\corref{mycorrespondingauthor}}
\cortext[mycorrespondingauthor]{Corresponding author:}
\ead{contact@soumick.com}


\address[1]{Faculty of Computer Science, Otto von Guericke University Magdeburg, Germany}
\address[2]{Biomedical Magnetic Resonance, Otto von Guericke University Magdeburg, Germany}
\address[3]{Data and Knowledge Engineering Group, Otto von Guericke University, Magdeburg, Germany}
\address[4]{German Centre for Neurodegenerative Disease, Magdeburg, Germany}
\address[5]{Centre for Behavioural Brain Sciences, Magdeburg, Germany}
\address[6]{Human Technopole, Milan, Italy}

\begin{abstract}
Deep learning segments cerebral vessels in 7~Tesla (7T) Time-of-Flight Magnetic Resonance Angiography (TOF-MRA) well, but it needs voxel-wise 3D annotations, which are slow to produce at 0.3~mm resolution. DILITHIUM trains a 3D WNet, built from Attention U-Nets or from U-Nets with multi-scale supervision, either without labels (soft normalised cut and perceptual reconstruction losses) or with 2D Maximum Intensity Projections (MIPs) of the annotations as the only labels. In 5-fold cross-validation on 14 StudyForrest volumes with four held-out test volumes, unsupervised models reached a median Dice of 53.8--54.3 on the three artefact-free test volumes. MIP supervision raised this to 60.6--64.8, in at least four of five folds and in every test volume, recovering 7 to 10 of the 25 Dice points between unsupervised and fully supervised training. Binary masks also need no 3D labels: choosing the output channel on MIP annotations and the threshold from the expected vessel volume fraction gave 52.7--65.1, not distinguishable from 3D calibration for five of six models, whereas label-free binarisation failed. We also report where the models fail: most false-positive voxels (median 76\%) lie outside the brain, and a volume with wrap-around artefacts lowered all methods, including supervised ones. 
\end{abstract}


\end{frontmatter}


\section{Introduction}

Cerebrovascular segmentation from high-resolution Magnetic Resonance Angiography (MRA) underpins the detection of pathologies including stenosis, thrombosis and aneurysms, and supports clinical assessment of degenerative conditions such as cerebral small vessel disease and vascular dementia. Time-of-Flight (TOF) MRA at 7~Tesla (7T) achieves sub-millimetre isotropic resolution (0.3~mm), revealing vascular structures as small as one to two voxels in diameter. This level of detail is valuable for research and diagnosis, but introduces considerable challenges for automated segmentation.

Deep learning methods, particularly variants of the U-Net~\cite{UNet} architecture, have demonstrated strong performance for vessel segmentation when trained with dense voxel-level annotations~\cite{DS6, UNet-MSS}. However, producing such annotations for high-resolution 3D MRA volumes is highly time-consuming: fully manual annotation of a single clinical-resolution TOF-MRA scan has been reported to take 6--8 hours, and about 2 hours even with semi-automatic pre-segmentation~\cite{bernadotte2025semiautomatic}; see also~\cite{livne2019unet, tetteh2020deepvesselnet}. At 7T, a single volume comprises hundreds of slices at 0.3~mm resolution and depicts many more small vessels, which makes manual segmentation particularly laborious~\cite{DS6, chatterjee2024smile}. Semi-automated annotation tools such as ilastik~\cite{ilastik}, which propagates sparse manual labels through the volume with a pixel classifier, and 3D~Slicer~\cite{3DSlicer} can reduce this burden, yet the resulting segmentations are noisy and incomplete, with gaps and missed small vessels~\cite{DS6, chatterjee2024smile}; even optimised automatic pre-segmentations agree only moderately with manual labels~\cite{bernadotte2025semiautomatic}. Manual annotations are also subjective: expert labels of the same vessels differ, including for the lenticulostriate arteries at 7T~\cite{li2024lsa7t, avadiappan2020automated}, and agreement tends to be lower for small vessels than for the main arteries~\cite{yang2026topcow}. This annotator-dependent variation directly affects supervised models trained on such labels.

Maximum Intensity Projections (MIPs), which project the brightest voxel along each depth column onto a 2D image, offer a less expensive form of supervision. MIPs have been used for pathology detection~\cite{MIPAdachi, MIPHu}, cerebrovascular segmentation~\cite{MIPGan}, intracranial vascular assessment~\cite{MIPCao} and pulmonary nodule detection~\cite{MIPZheng}. Using annotated 2D MIPs as weak labels for 3D segmentation replaces the annotation of a volume by that of a few planar images, though the dimensional reduction introduces ambiguity regarding depth assignment.

Reducing annotation is only useful if the resulting models can be trusted. For a label-efficient method, this means knowing how much of the gap to full supervision it closes, how consistent its results are across training runs and test scans, how much annotation is still needed before it produces a usable segmentation, and where it fails.

This work presents DILITHIUM\footnote{DILITHIUM: \textbf{D}eep learning \textbf{I}mplementations with \textbf{L}imited supervision for \textbf{I}mage segmentation of \textbf{T}ime-of-Flight \textbf{H}igh-resolution \textbf{I}mages with \textbf{U}nsupervised and weakly-supervised \textbf{M}odels}, a framework for cerebrovascular segmentation in 7T TOF-MRA with reduced annotation. We study two pipelines: an unsupervised approach using modified WNet~\cite{WNet, AttentionWNet} architectures trained with a soft normalised cut loss, and a weakly supervised variant in which a MIP-based loss~\cite{VSeg-MIP} replaces the normalised cut loss. We measure how much each form of supervision contributes, how much annotation is still needed to turn the network outputs into a segmentation, and whether fusing the two pipelines by vessel diameter helps. We show that the weakly supervised pipeline can go from training to binary masks with 2D projection labels alone, used both for training and for choosing the output channel, plus one prior number for the threshold: the expected vessel volume fraction (here taken from the training annotations). To make these results verifiable, we report consistency over folds and test volumes rather than single scores, analyse the failure modes, including on a scan with wrap-around artefacts, and release the code and all trained models.

\subsection{Contributions}
The principal contributions of this work are:
\begin{enumerate}
    \item Unsupervised and MIP-supervised 3D WNet pipelines (Attention WNet, and MSS WNet built from U-Nets with multi-scale supervision, UNet-MSS) for vessel segmentation in 7T TOF-MRA, evaluated with 5-fold cross-validation on held-out annotated volumes against supervised baselines, including a volume with wrap-around artefacts.
    \item Evidence that 2D projection labels are an effective substitute for 3D annotation in training: MIP supervision improved on unsupervised training in at least four of five folds and in every test volume, recovering 7 to 10 of the 25 Dice points to full supervision, with the largest recall gain for medium-sized vessels.
    \item A binarisation that needs no 3D annotation, with the output channel chosen on MIP annotations and the threshold set by the expected vessel volume, which was not distinguishable from 3D calibration for five of six models; and the finding that fully label-free binarisation fails.
    \item Analyses of where the methods succeed and fail: recall by vessel diameter, location of false positives, the intensity pre-threshold, and diameter-based fusion of the two pipelines.
    \item Public code and all 30 trained models (six configurations, five folds each), with step-by-step instructions for applying, recalibrating and retraining them on new data (see the Data Availability Statement and Code Availability sections).
\end{enumerate}

\subsection{Related Work}

We survey the methods most relevant to DILITHIUM, covering unsupervised segmentation, weakly supervised and semi-supervised vessel segmentation, MIP-based approaches, normalised cut methods in deep learning, and the particular challenges of 7T TOF-MRA.

\subsubsection{Unsupervised Segmentation Methods}

The WNet architecture~\cite{WNet} introduced a fully unsupervised approach to image segmentation by coupling an encoder that produces $K$-class soft assignments with a decoder that reconstructs the input from these assignments. The encoder is trained with a differentiable approximation of the normalised cut objective, whilst the decoder provides a reconstruction loss that regularises the learned clusters. Mitta et al.~\cite{AttentionWNet} extended the WNet to 3D volumetric data by replacing the 2D U-Nets with 3D Attention U-Nets~\cite{AttentionUnet}, employing depth-separable convolutions~\cite{DepthSepConv} and adapting the soft normalised cut loss for three-dimensional neighbourhoods. Applied to the CHAOS liver segmentation challenge~\cite{CHAOS2021}, this Attention WNet achieved a Dice coefficient of 0.88 on selected regions of interest. Post-processing with Conditional Random Fields~\cite{CRF} was used to refine boundaries and recover edges. The present work adapts this architecture for cerebrovascular segmentation at 7T.

Beyond WNet-based methods, several alternative unsupervised segmentation approaches have been proposed. Ji et al.~\cite{Ji2019IIC} introduced Invariant Information Clustering (IIC), which maximises mutual information between cluster assignments of an image and its augmented counterpart. Kim et al.~\cite{WeakSupUnsup} proposed differentiable feature clustering, training a convolutional network to produce pixel-level cluster assignments by backpropagating through a differentiable clustering objective. Melas-Kyriazi et al.~\cite{MelasKyriazi2022DeepSpectral} demonstrated that deep spectral methods, which combine deep feature extraction with spectral decomposition, provide a strong baseline for unsupervised semantic segmentation. Whilst these methods have shown promise on natural images, their application to 3D medical imaging, and specifically to vessel segmentation, remains limited. The WNet was selected for this study because its encoder--decoder structure accommodates volumetric data and its training objectives require no labels.

\subsubsection{Semi-Supervised and Weakly Supervised Vessel Segmentation}

Several approaches have sought to reduce annotation requirements for vessel segmentation. DS6~\cite{DS6} introduced a deformation-aware semi-supervised learning framework that trains on noisy labels generated by semi-automated tools, using consistency regularisation between original and elastically deformed inputs. This method demonstrated that imperfect labels, when combined with appropriate regularisation, can yield segmentations approaching fully supervised quality. Scribble-based supervision~\cite{scribbleSup} has been explored as an alternative to dense annotation, requiring only sparse scribble annotations to guide segmentation. Graph-based approaches for weakly supervised segmentation~\cite{WeakSupGrapghBased} learn community structures within image-part graphs to propagate sparse labels. Tang et al.~\cite{NcutLoss} proposed a normalised cut loss for weakly supervised convolutional neural network (CNN) segmentation, demonstrating that graph-cut objectives can serve as effective regularisers when supervision is limited.

More recently, Guo et al.~\cite{Guo2024MIP} addressed 3D vascular segmentation supervised by 2D annotation of maximum intensity projections, showing that MIP annotations can guide volumetric learning, though with limitations in depth assignment. Dima et al.~\cite{Dima2023MIP} explored 3D arterial segmentation from single 2D projections with depth supervision, introducing depth-aware losses to mitigate the ambiguity inherent in projection-based supervision. DILITHIUM differs from these approaches in studying unsupervised normalised-cut training and MIP-based weak supervision with the same WNet architecture, and in measuring how much annotation each stage of the pipeline needs at ultra-high field strength.

\subsubsection{MIP-Based Approaches}

Maximum Intensity Projection (MIP) compresses a 3D volume into a 2D image by selecting the maximum intensity value along each depth column. This technique reveals a larger proportion of the vasculature than any single 2D slice and is widely used for clinical visualisation. Adachi et al.~\cite{MIPAdachi} employed MIPs of contrast-enhanced breast magnetic resonance imaging (MRI) with RetinaNet for lesion detection, achieving an area under the receiver operating characteristic curve (AUC) that surpassed human readers ($p = 0.002$). Hu et al.~\cite{MIPHu} similarly used MIPs of dynamic contrast-enhanced MRI for breast lesion classification. Gan et al.~\cite{MIPGan} exploited the property that MIPs reveal a greater proportion of the cerebrovascular tree to perform iterative statistical segmentation from MIP images projected along fixed axes. Cao et al.~\cite{MIPCao} used MIPs of computed tomography (CT) angiography to evaluate intracranial vascular status in acute ischaemic stroke, and Zheng et al.~\cite{MIPZheng} investigated MIP slab thickness effects in deep learning-based pulmonary nodule detection.

Chatterjee et al.~\cite{VSeg-MIP} introduced MIP-Loss for vessel segmentation, comparing MIPs of predicted 3D patches against corresponding patches on annotated MIPs using Focal Tversky Loss~\cite{FTL}. The authors hypothesised that this comparison allows the network to perceive vessel structures that are oblivious to voxel-wise similarity measures alone. Multi-axial MIP-Loss, computed across all three principal axes, was proposed to provide richer supervision, though at the cost of increased false positives due to bias towards regions with dense vessel branches. This MIP-Loss framework is adopted and extended here within the WNet architecture.

\subsubsection{Normalised Cuts and Spectral Methods in Deep Learning}

The normalised cut criterion, introduced by Shi and Malik~\cite{ShiMalik2000}, partitions a graph by minimising the ratio of cut edges to total edge weight within each partition. This spectral clustering approach produces balanced, globally coherent partitions and has been widely adopted in image segmentation. The WNet~\cite{WNet} incorporated a differentiable soft approximation of the normalised cut as a training objective, enabling end-to-end learning of cluster assignments without labels. Tang et al.~\cite{NcutLoss} further developed normalised cut losses for weakly supervised CNN segmentation, demonstrating that graph-cut objectives provide effective regularisation for neural network-based segmentation. The soft normalised cut (Soft NCut) loss employed here uses an efficient approximation in which each voxel's intensity is compared with the probability-weighted mean intensity of each class rather than with every other voxel, combined with a spatial kernel over a local neighbourhood (Section~\ref{sec:unsuppipe}). With $K = 5$ classes, the vessels are not a separate partition on their own; the vessel signal is carried by the soft assignment to one of the classes, which a binarisation step turns into a mask (Section~\ref{sec:binarisation}).

\subsubsection{Challenges of 7T TOF-MRA Segmentation}

Ultra-high field MRI at 7T offers substantially improved signal-to-noise ratio compared to clinical 1.5T and 3T scanners, enabling visualisation of sub-millimetre vascular structures. However, several characteristics of 7T imaging complicate automated segmentation. B1+ field inhomogeneity, which becomes more pronounced at higher field strengths, causes spatially varying flip angles and hence non-uniform signal intensity across the imaging volume~\cite{SF7TeslaDataset}. Regions of poor B1+ coverage may exhibit reduced vessel-to-background contrast, undermining the intensity-based assumptions on which both manual annotation and automated methods depend. Multi-slab (MOTSA) TOF acquisition~\cite{parker1991motsa} introduces slab-boundary (`venetian blind') artefacts: spin saturation makes the blood signal non-uniform across each excitation slab~\cite{ding1994venetian}, producing intensity discontinuities at slab interfaces~\cite{blatter1993motsa, liu1998slinky} that can interrupt the apparent continuity of vessels~\cite{do2018variableslab}; such artefacts also occur in high-resolution multi-slab TOF at 7T~\cite{mattern2018pmc}. Furthermore, the high spatial resolution and signal at 7T reveal a dense network of fine vessels, such as the lenticulostriate and pontine arteries~\cite{cho2008lsa7t, hendrikse2008lsa7t}, many of which are less well depicted, or not visible, at 3T~\cite{vonmorze2007tof7t, shi2023tof3t5t7t}, increasing the complexity of the segmentation task and the density of overlapping structures in MIP representations. These factors motivate methods that do not depend on dense voxel-wise annotation, and they are revisited in the discussion of MIP-based weak supervision (Section~\ref{sec:mip_effect}).

\section{Methodology}
DILITHIUM proposes unsupervised and weakly supervised methods for vessel segmentation, based on the WNet~\cite{WNet, AttentionWNet} architecture. The weakly supervised method extends this with MIP-based supervision~\cite{VSeg-MIP}. A fusion of the outputs of both pipelines by vessel diameter is also evaluated.
\begin{figure*}[!tbp]
\centering
\includegraphics[width=\textwidth]{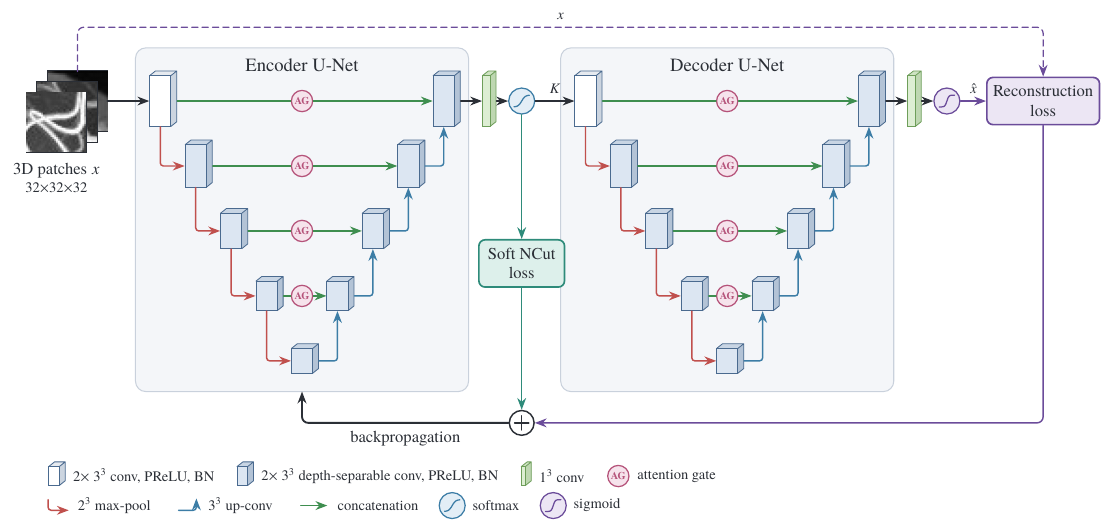}
\caption{The Attention WNet architecture for 3D patch-based vessel segmentation. Adapted from Ref.~\cite{AttentionWNet}.}
\label{fig:AttWNet}
\end{figure*}
\begin{figure*}[!tbp]
\centering
\includegraphics[width=\textwidth]{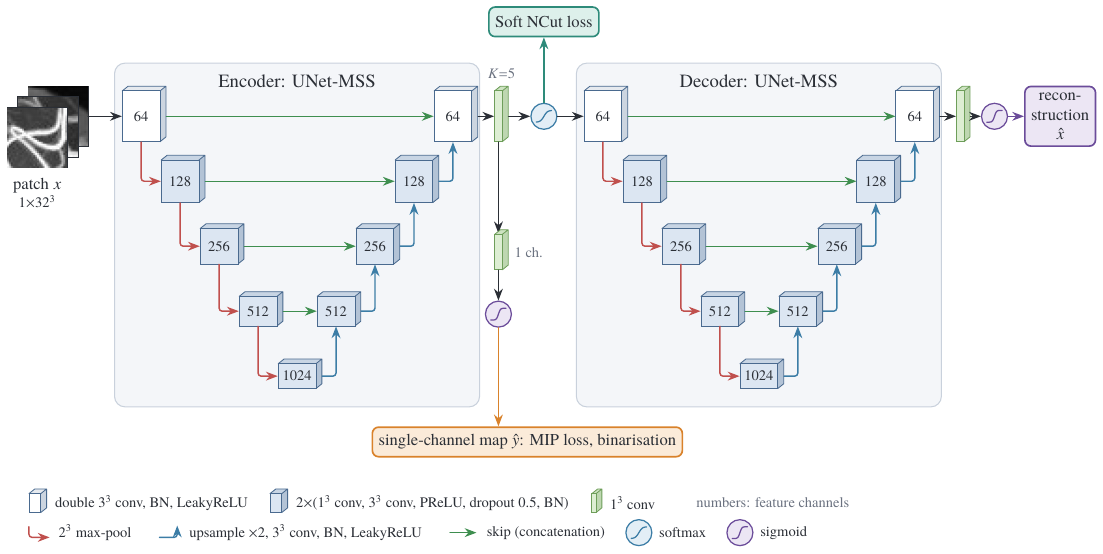}
\caption{MSS WNet as implemented: the Attention U-Nets of~\cite{AttentionWNet} are replaced by two U-Nets with multi-scale supervision (UNet-MSS)~\cite{UNet-MSS} (encoder and decoder). A $1^3$ convolution of the encoder output gives $K = 5$ logits; their softmax (class probabilities) feeds the soft normalised cut (Soft NCut) loss and the decoder, and a second $1^3$ convolution with a sigmoid gives the single-channel map used by the maximum intensity projection (MIP) loss. The deep-supervision outputs of UNet-MSS are computed but not used, and are not shown.}
\label{fig:MSSWNet}
\end{figure*}

\subsection{WNet Architecture with Attention UNet}
The Attention WNet (Fig.~\ref{fig:AttWNet}) follows the architecture of~\cite{AttentionWNet}, comprising 18 3D convolutional blocks (nine per U-Net) built from $1\times1\times1$ and $3\times3\times3$ convolutions, with Parametric Rectified Linear Unit (PReLU)~\cite{PReLU} activation and 2$\times$2$\times$2 max pooling. Instance normalisation is replaced with 3D Batch Normalisation~\cite{BN} to accommodate batch-wise training of 3D patches; no dropout is used in this variant.

\subsection{WNet Architecture with UNet-MSS}
The MSS WNet (Fig.~\ref{fig:MSSWNet}) replaces the Attention U-Nets~\cite{AttentionUnet} with UNet-MSS~\cite{DS6, UNet-MSS}, a multi-scale architecture that concatenates feature maps from each upsampling stage with corresponding downsampling outputs. Previous work~\cite{DS6, VSeg-MIP} has demonstrated that UNet-MSS is better suited to learning representations of vasculature as small as one to two voxels in diameter. Its convolutional blocks are built from $1\times1\times1$ and $3\times3\times3$ convolutions, and 3D dropout ($p=0.5$) follows each of these blocks in both the contracting and expanding paths. The deep-supervision outputs of UNet-MSS are computed but not used by any loss of the WNet.
\begin{figure*}[!tbp]
\centering
\includegraphics[width=\textwidth]{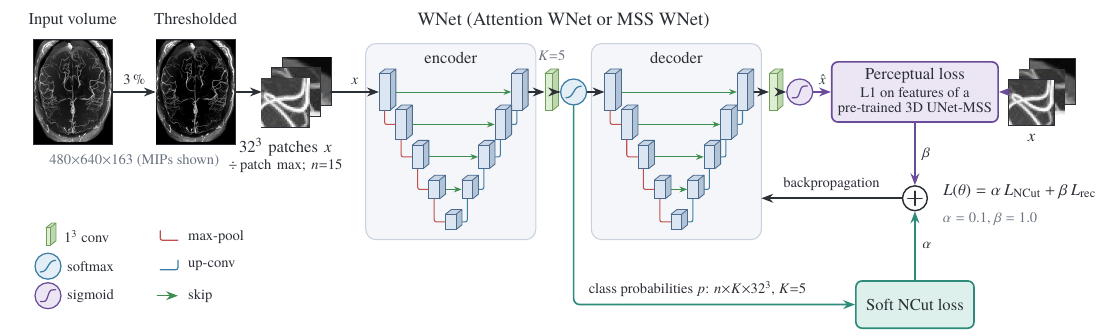}
\caption{Unsupervised training pipeline: 3D patches are fed to the WNet encoder for K-class clustering via Soft NCut loss, then reconstructed by the decoder.}
\label{fig:UnsupPipeline}
\end{figure*}

\subsection{3D Patch-Based Training}
The full 3D MRA volumes (480$\times$640$\times$163 voxels) exceed available graphics processing unit (GPU) memory, necessitating a patch-based training approach following~\cite{DS6}. Each volume is divided into 32$\times$32$\times$32 patches using the SRDataset utility~\cite{SRDataset}. In each training iteration, a shuffled batch of patches drawn from multiple subjects is presented to the network, facilitating generalisation across anatomical regions.

\subsubsection{Unsupervised Vessel Segmentation Pipeline}
\label{sec:unsuppipe}
Fig.~\ref{fig:UnsupPipeline} illustrates the fully unsupervised training pipeline. Input patches pass through the WNet encoder, which produces $K$-class soft assignments through convolutional blocks in the contracting path and upsampling followed by convolution in the expanding path. Skip connections use attention gates (Attention WNet) or feature concatenation (MSS WNet).
\begin{figure*}[!tbp]
\centering
\includegraphics[width=\textwidth]{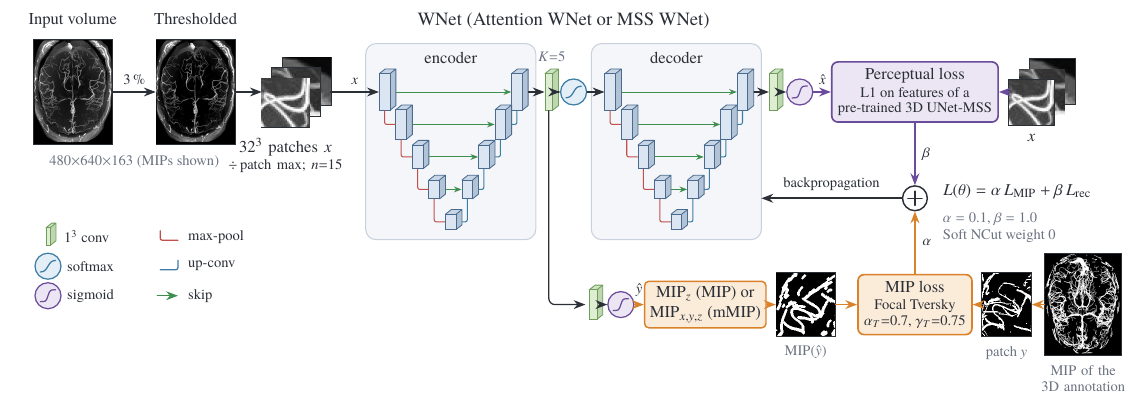}
\caption{Weakly supervised training pipeline as implemented. The single-channel map is projected along the axial axis (MIP) or along all three axes (mMIP) and compared with the corresponding projections of the 3D annotation by the Focal Tversky loss; the reconstruction branch is trained with the perceptual loss. The Soft NCut loss has weight 0 in this pipeline.}
\label{fig:WeakSupPipeline}
\end{figure*}

The final output of the encoder is a 64-channel feature map~(with spatial dimensions matching the input patch). It is passed through a 1x1x1 convolution to map this 64-channel representation onto a K-dimensional representation where K is the number of classes arbitrarily chosen for the unsupervised segmentation. This K-dense prediction is then subject to softmax activation and used for Soft NCut loss calculation. The K-dense predictions are passed through the decoder network where the network attempts to reconstruct the original image using the K-dense feature maps. The final output of the decoder is a result of 1x1x1 convolution that maps the 64-channel feature map back to the original input.

\textbf{Soft-Normalised Cut Loss:} The K-class approximations generated by the encoder are evaluated against the cohesion and separation using the Soft-Normalised Cut Loss~(Soft NCut Loss). The normalised K-dense predictions obtained from the encoder are passed through Softmax to obtain a soft version of the Normalised Cut following~\cite{WNet}. Replacing arg max with soft NCuts to obtain K-class predictions allows an end-to-end differentiable gradient computation. The loss is calculated as shown in Eq.~\ref{eq:SNCutLoss}~\cite{WNet}, where $A_{K}$ is a set of pixels in segment K, V is the set of all pixels and $\omega$ weights pairs of voxels (Eq.~\ref{eq:SNCutWeights}). Here, $p(u = A_{K})$ represents the probability of node u in the segment belonging to class $A_{K}$, and is computed by the encoder. The Soft-NCut Loss is thus calculated as a summation of ratios of class probability for each pixel belonging to each cluster in K-clusters. In the implementation used here, the weights follow an efficient approximation (Eq.~\ref{eq:SNCutWeights}): the intensity term compares the intensity $F_v$ of voxel $v$ with the probability-weighted mean intensity $\mu_k$ of class $k$ in the patch, and the spatial term $G$ acts over a $9\times9\times9$ neighbourhood (radius 4), with $\sigma_I = 10$ and $\sigma_X = 4$. Because the inputs lie in $[0,1]$, the intensity term stays between 0.990 and 1, so the loss acts essentially as a spatial cohesion term on the soft class assignments; intensity information enters training through the reconstruction loss.

\begin{equation} \label{eq:SNCutLoss}
\begin{split}
    Soft-NCut Loss(V,K) = \\
    K - \sum_{K=1}^K { \sum _{u \in V} p(u = A_{K}) \sum _{v \in V} \omega(u,v)p(v = A_{K}) \over \sum _{u \in V} p(u = A_{K}) \sum _{t \in V} \omega(u,t)}
\end{split}
\end{equation}

\begin{equation} \label{eq:SNCutWeights}
\omega_k(u,v) = \exp\left(-\frac{(F_v-\mu_k)^4}{\sigma_I^2}\right) G(X_u - X_v), \quad G(d) = \exp\left(-\frac{\lVert d \rVert^4}{2\sigma_X^2}\right)
\end{equation}

\textbf{Reconstruction Loss:} The decoder network helps optimise the learned set of clusters by reconstructing the original input from the K-dense predictions. Here, perceptual loss~\cite{SRDataset}\footnote{The code is adapted from \href{https://github.com/soumickmj/FTSuperResDynMRI/tree/main/utils/pLoss}{https://github.com/soumickmj/FTSuperResDynMRI}} is used to calculate the reconstruction loss. The perceptual loss compares the input and the reconstruction through the features (five encoder levels, L1 distance) of a pre-trained 3D UNet-MSS~\cite{UNet-MSS}. This network was trained for vessel segmentation on other data and never saw StudyForrest volumes, so the unsupervised pipeline uses no annotation of the target data but inherits vessel-related features through this loss.
\begin{equation} \label{eq:UNsupLoss}
Loss(\theta) = \alpha * Loss_{Soft-NCut} + \beta * Loss_{Reconstruction}
\end{equation}

The overall loss is calculated as a weighted sum of Soft-NCut Loss and Reconstruction Loss as shown in Eq.\ref{eq:UNsupLoss}, where $\theta$ represents the network parameters, $\alpha$ and $\beta$ are the coefficients of Soft-NCut Loss and Reconstruction Loss respectively ($\alpha = 0.1$, $\beta = 1.0$).

\subsubsection{Weakly-Supervised Vessel Segmentation Pipeline}
\label{sec:weakpipe}
Fig.~\ref{fig:WeakSupPipeline} depicts the 3D patch-based training pipeline with weak supervision in the form of annotated 2D MIPs of the 3D volumes. The network architecture is similar to the unsupervised learning pipeline where either Attention WNet or UNet-MSS WNet is used for learning K-dense representations of the input 3D patches whilst refining the cluster assignments through the reconstruction network. In this study, the 2D labels are the MIPs of the 3D manual annotations along the corresponding axes, which simulates the annotation of projections; they serve as the weak labels. 

In parallel to the softmax, a $1\times1\times1$ convolution maps the $K$-channel encoder output (before the softmax) to a single-channel map, followed by a sigmoid~(nx32x32x32 where n represents the batch size). The MIP~(s) of this reduced feature representation is compared against the corresponding patch on the annotated MIP~(s) of the 3D volume and is incorporated as MIP-Loss to optimise the network. 

\textbf{Loss Calculation:} The MIP comparisons are incorporated in the network optimisation in the form of MIP-Loss as presented in the study~\cite{VSeg-MIP}. Both single-axis MIP-Loss and multi-axial MIP-Loss are employed to learn more accurate class assignments. The Focal Tversky Loss~(FTL)~\cite{FTL} ($\alpha_{T}=0.7$, $\gamma_{T}=0.75$) is used to calculate MIP-Loss and the single-axis MIP-Loss is calculated as shown in Eq.\ref{eq:MIPLossSingle}. $\hat{y}$ is the single-channel sigmoid map and $y$ denotes the corresponding patch extracted from the annotated MIP of the 3D volume $Y$. The multi-axial MIP-Loss is calculated as a weighted sum of FTL between MIP comparisons along each principal axis, i.e., x, y and z, as shown in Eq.\ref{eq:MIPLossMulti}, where $\gamma$ is the weight assigned to each axis~(here all axes are weighted equally) and $\theta$ is the set of network parameters.
\begin{equation} \label{eq:MIPLossSingle}
L_{MIP}(\theta) = \text{FTL}(\text{MIP}(\hat{y}),\, y)
\end{equation}
\begin{equation} \label{eq:MIPLossMulti}
L_{MIP}(\theta) = \gamma * (L_{MIP,x} (\theta) + L_{MIP,y} (\theta) + L_{MIP,z} (\theta))
\end{equation}
\begin{equation} \label{eq:WeakSupLoss}
Loss(\theta) = \alpha * Loss_{MIP} + \beta * Loss_{Reconstruction}
\end{equation}

Reconstruction loss is calculated as in the unsupervised pipeline. The overall loss is a weighted sum of MIP-Loss and Reconstruction Loss (Eq.~\ref{eq:WeakSupLoss}), where $\alpha$ and $\beta$ are the respective coefficients ($\alpha = 0.1$, $\beta = 1.0$).

\subsection{Intensity Normalisation}
\label{sec:norm}
During training, each $32^3$ patch is divided by its own maximum (the inputs are non-negative, so the values lie in $[0,1]$). At inference, all patches of a volume are divided by the maximum intensity of that volume after pre-thresholding (Section~\ref{sec:preproc}), so that every patch of a volume shares one intensity scale; with per-patch normalisation at inference, patches that contain only background or parenchyma would be stretched to the full intensity range.

\subsection{Binarisation of the Network Outputs}
\label{sec:binarisation}
The encoder outputs $K=5$ softmax channels and, through a $1\times1\times1$ convolution followed by a sigmoid, a single-channel map (Section~\ref{sec:weakpipe}). Patches are extracted with a stride of 16 voxels in every direction, and predictions of overlapping patches are averaged. Four procedures turn these outputs into a binary vessel mask; they differ in how much annotation they use.

\textit{Label-free binarisation.} No annotation is used. For the unsupervised models, every voxel is assigned to its arg-max cluster, and the cluster with the highest mean input intensity is taken as the vessel class, following the assumption that vessels are the brightest structures in TOF-MRA. For the weakly supervised models, the single-channel map is thresholded with Otsu's method, following~\cite{OMELETTE}.

\textit{3D calibration.} For each cross-validation fold, the binarisation rule is chosen on that fold's validation volumes, which are annotated but not used for training (two or three volumes per fold). A candidate rule thresholds one output channel (one of the $K$ softmax channels or the single-channel map), with either polarity, at a per-volume quantile $q \in \{0.95, 0.97, 0.98, 0.985, 0.99, 0.993, 0.995, 0.997\}$, giving 96 candidate rules. The rule with the highest median Dice over the validation volumes is applied unchanged to the test volumes; the test volumes are never used to choose it.

\textit{MIP-only calibration.} To test whether the 2D annotations used for weak supervision suffice to choose the rule, each of the 96 candidate rules is scored on the fold's validation volumes by the Dice coefficient between the axial MIP of the binary mask and the axial MIP of the annotation, and the rule with the highest median score is applied to the test volumes. Only one annotated 2D projection per validation volume is used. As a secondary variant, the score is averaged over the three axis-aligned projections.

\textit{2D calibration.} The output channel and polarity are those of the MIP-only rule; the threshold is then set per volume so that the final mask contains a fixed fraction $f^{\ast}$ of the voxels, found by bisection over the quantile. $f^{\ast}$ is one number per fold: the median vessel fraction of the annotations of that fold's training volumes (1.04--1.20\% of the voxels). In practice, such a prior could come from any annotated TOF-MRA data of similar coverage. Its sensitivity is tested by scaling $f^{\ast}$ by 0.75 and 1.25.

In all procedures, connected components smaller than 32 voxels are then removed (morphological area-opening~\cite{areaOpening}), and the mask is dilated with a spherical structuring element of radius one voxel to reconnect interrupted thin vessels~\cite{OMELETTE}.

\subsection{Composite Segmentation by Vessel Diameter}
The unsupervised and weakly supervised pipelines may differ in how well they capture vessels of different calibres. To test whether the two can be combined, binary masks from an unsupervised model ($U$) and a weakly supervised model ($W$) of the same fold are fused by vessel diameter. At each foreground voxel, the diameter is estimated as twice the Euclidean distance to the background, maximum-filtered over a $5\times5\times5$ neighbourhood. The composite keeps the voxels of $U$ whose estimated diameter exceeds 2 voxels (about 0.6~mm) and the voxels of $W$ whose estimated diameter is at most 2 voxels; diameters are computed on the masks before the final dilation, and the fused mask is then dilated as above. The plain union $U \cup W$ is reported for comparison. The primary pairing is MSS WNet Unsup with MSS WNet MIP; the three other pairings of the same encoder are also reported.

\subsection{Dataset and Data Preparation}
The resolution of the biomedical images obtained using the MRI technique depends on the strength of the magnetic field used by the scanner. Most installed MRI systems operate at 1.5~Tesla~(T) or below~\cite{moser2012sevenT}, and 1.5~T remains the dominant field strength in clinical use~\cite{hennig2025quovadis}, although 3~T systems have been in clinical use since the early 2000s~\cite{hennig2025quovadis} and the first 7~T system was cleared for clinical use in 2017~\cite{fda2017terra}. The experiments use 18 of the 20 high-resolution intracranial images acquired with a 7T MRI scanner in the StudyForrest~\cite{SF7TeslaDataset}\footnote{\url{https://studyforrest.org}} dataset. 

The data acquisition was a part of the study~\cite{SF7TeslaDataset}, involving 20 right-handed participants with a mean age of 26 years and native German-speaking individuals. The study recorded Functional MRI~(fMRI), physiological and structural MRI data of all the participants using 3T and 7T MRI scanners. The 3D multi-slab Time-Of-Flight~(TOF) angiography data was recorded with 7T for the Field-of-View~(FoV) of fMRI whilst individuals were subject to an audio movie. A resolution of 0.3 mm was achieved using four slabs with 52 slices~(of thickness 0.3 mm) each, an in-plane resolution of 0.3 $\times$ 0.3 mm, generalised autocalibrating partially parallel acquisition (GRAPPA) acceleration factor 2, right-to-left phase encoding, 15.4\% slice oversampling, repetition time (TR) 24 ms and echo time (TE) 3.84 ms. After vendor slab combination and removal of inter-slab overlap, the volumes have 480 $\times$ 640 $\times$ 163 voxels, with two exceptions among those used here: one cross-validation volume of 512 $\times$ 640 $\times$ 163 voxels (0.3125 $\times$ 0.3125 $\times$ 0.3~mm) and one test volume with 150 slices.

Of the 20 StudyForrest volumes, 18 have expert annotations from the SMILE-UHURA challenge~\cite{chatterjee2024smile}; the two without annotation were not used. Fourteen annotated volumes form the cross-validation pool and four form the held-out test set, the same split as in~\cite{VSeg-MIP}. One of the four test volumes shows phase wrap-around artefacts (WAA), which arise when tissue extends beyond the field of view along the phase-encoding direction. Following~\cite{VSeg-MIP}, results are reported separately for the three artefact-free test volumes and for the volume with WAA.

\subsubsection{Data Pre-Processing}
\label{sec:preproc}
\begin{figure}[!htbp]
\centering
\subcaptionbox{Thresholding Overview\label{fig:ThreshOverview}}{
\begin{subfigure}[b]{0.45\textwidth}
\includegraphics[width=\textwidth]{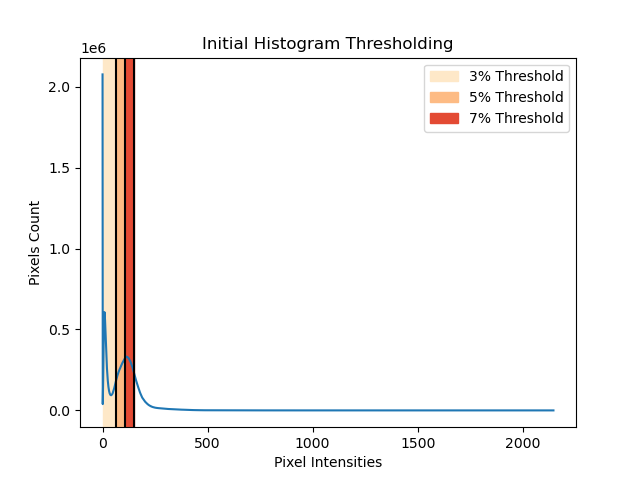}
\end{subfigure} }
\subcaptionbox{A Closer Look\label{fig:ThreshCloserLook}}{
\begin{subfigure}[b]{0.45\textwidth}
\includegraphics[width=\textwidth]{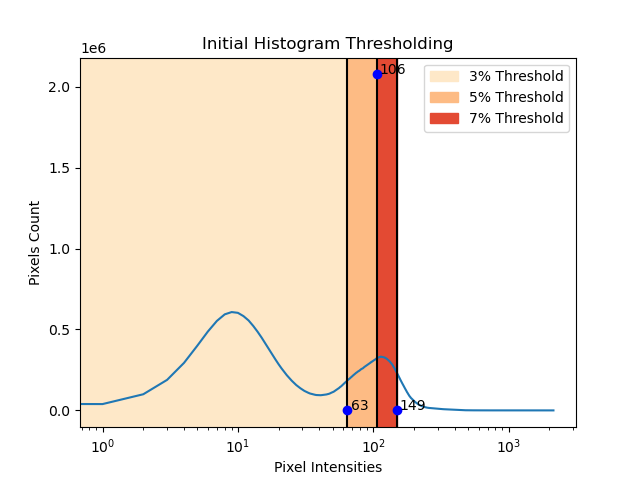}
\end{subfigure} }
\caption{Initial thresholding based on the histogram of pixel intensities to remove noise.}
\label{fig:HistThresh}
\end{figure}

\begin{figure}[!htbp]
\centering
\includegraphics[scale=0.2]{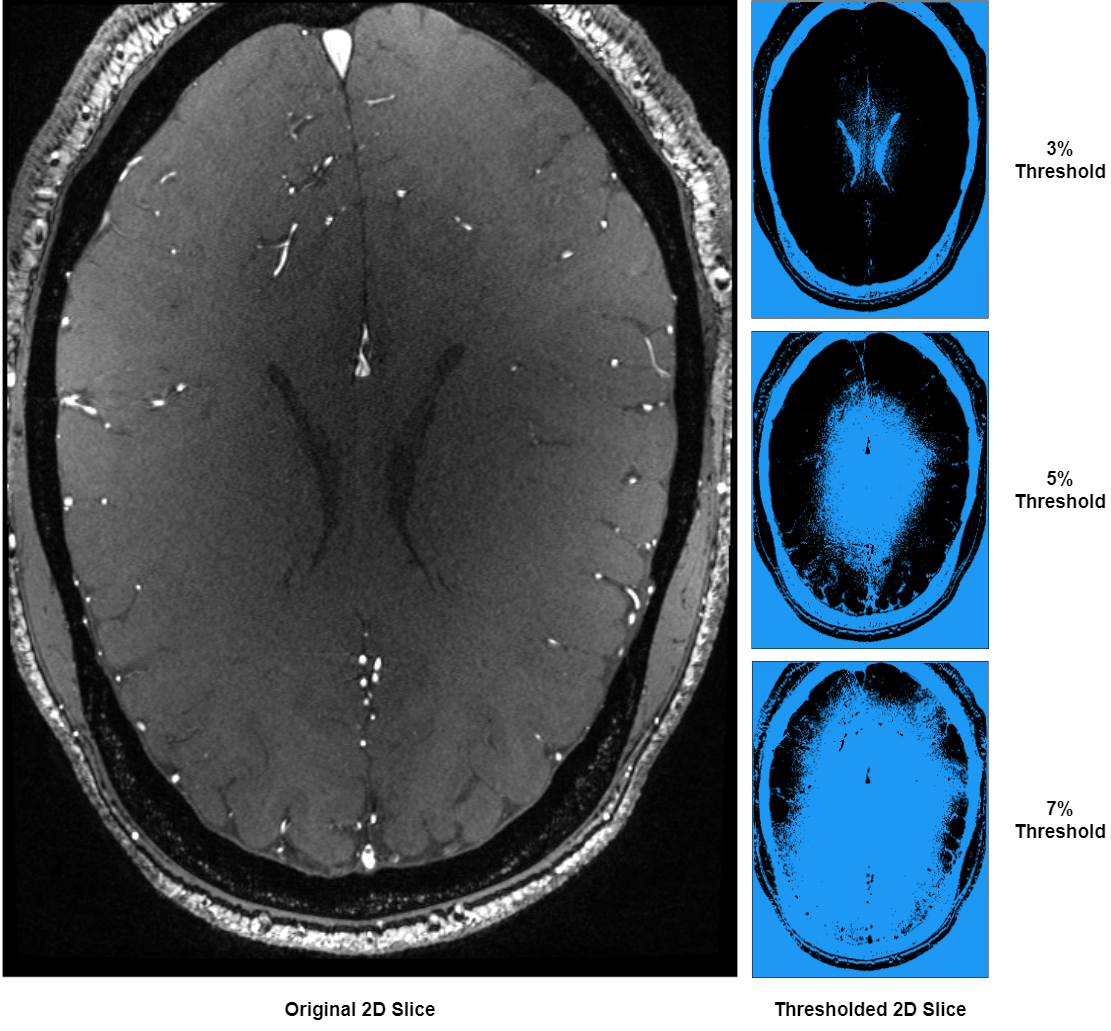}
\caption{Sample original 2D slice (left) and its 3\%, 5\% and 7\% thresholded counterparts (right). Pixels coloured blue are treated as noise and set to zero at each threshold level.}
\label{fig:threshSlices}
\end{figure}

Initial observation of the 3D MRA images in the dataset~\cite{SF7TeslaDataset} revealed that the pixel intensities outside the cranium are non-zero. Fig.\ref{fig:threshSlices} shows a sample 2D slice selected from one of the MRA volumes in the dataset. Visual analysis and the data acquisition approach as illustrated above reveal that the regions appearing brighter~(in the leftmost image), are the ones containing meaningful information regarding the blood vessels and the surrounding tissue. Subsequently, the darker regions do not represent vasculature and hence are treated as noise. These noisy pixels are set to zero with the help of histogram-based thresholding as shown in Fig.\ref{fig:HistThresh}.

A histogram is plotted by binning the pixel intensities in the range of minimum and maximum observed values in a 3D MRA image over a number of pixels. In the example shown in Fig.\ref{fig:ThreshOverview}, it is evident that the image contains more than 2 X $10^{6}$ pixels with intensities near 0. These pixels can be reset by applying a threshold over the pixel intensity bins. A closer look at the histogram as shown in Fig.\ref{fig:ThreshCloserLook}, illustrates different threshold levels using a percentage of the number of bins over the total number of bins~(maximum intensity value observed in the sample). In this example, the pixel intensities range from 0 to 2147. Therefore, a 3\% threshold results in an intensity threshold of 63, 5\% approximates to 106 and 7\% to 149 respectively. 

\begin{figure*}[!tbp]
\centering
\begin{subfigure}[b]{0.3\textwidth}
    \centering
    \includegraphics[width=\textwidth]{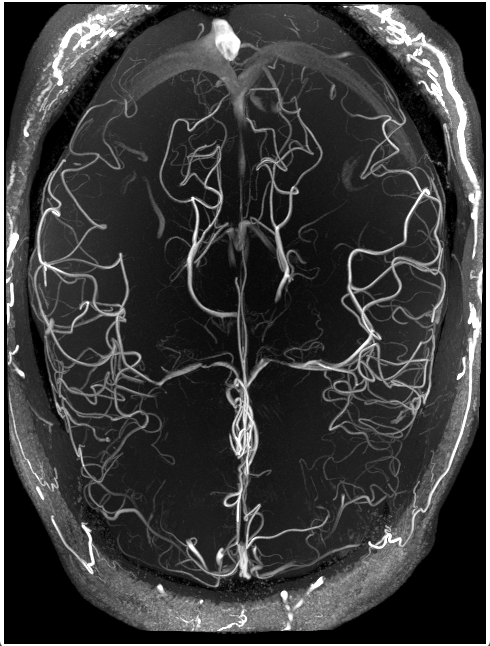}
    \caption{MIP of 3\% Thresholded Volume}
    \label{fig:Thresh3MIP}
\end{subfigure}
\begin{subfigure}[b]{0.3\textwidth}
    \centering
    \includegraphics[width=\textwidth]{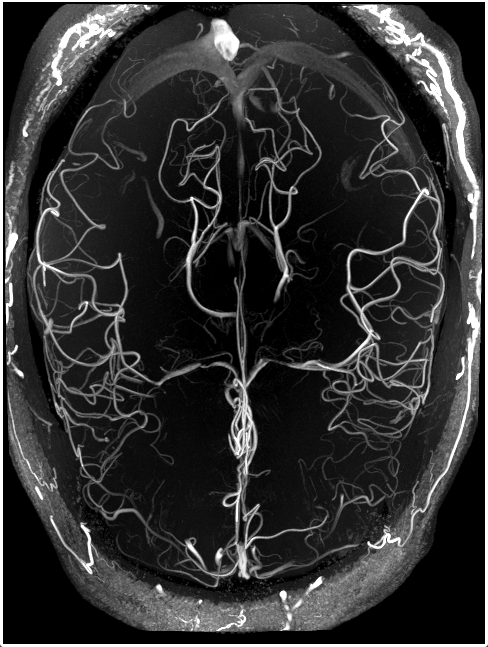}
    \caption{MIP of 5\% Thresholded Volume}
    \label{fig:Thresh5MIP}
\end{subfigure}
\begin{subfigure}[b]{0.3\textwidth}
    \centering
    \includegraphics[width=\textwidth]{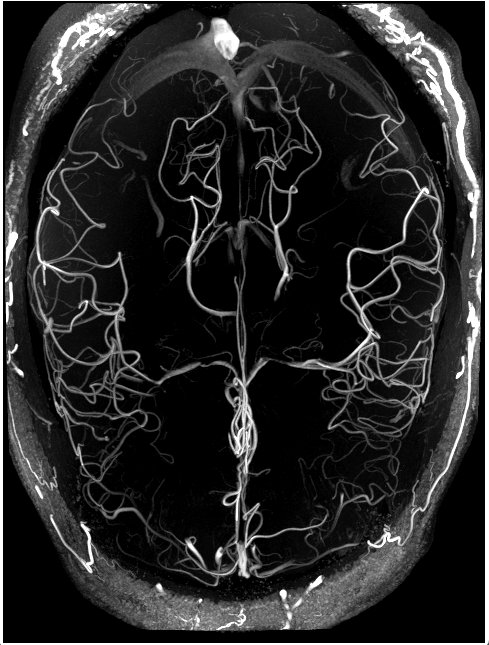}
    \caption{MIP of 7\% Thresholded Volume}
    \label{fig:Thresh7MIP}
\end{subfigure}
        
\caption{MIPs of the 3D magnetic resonance angiography (MRA) volume after initial histogram-based thresholding.}
\label{fig:ThreshMIP}
\end{figure*}

Figs.~\ref{fig:Thresh3MIP},~\ref{fig:Thresh5MIP} and~\ref{fig:Thresh7MIP} show MIPs after 3\%, 5\% and 7\% thresholding respectively. Higher levels remove more background and also more vessel voxels: across the 14 cross-validation annotations, the 3\% level removes a median of 0.5\% of the small-vessel voxels ($d \leq 2$ voxels), whereas the 7\% level removes a median of 23\% of the small-vessel, 9\% of the medium and 2\% of the large-vessel voxels (18\% of the small-vessel voxels in the volume shown). The 3\% threshold is used for all experiments; the unsupervised models were also trained and tested at 5\% and 7\% to measure the effect of this choice (Section~\ref{sec:res_prethreshold}).

\subsection{Experimental Setup}
Models were trained on single GPUs: NVIDIA H200 multi-instance partitions with 18~GB memory, A100 (80~GB) and Tesla V100-SXM2 (32~GB).

\subsubsection{Data Split and Cross-Validation}
The proposed approaches are trained on the high-resolution 7T 3D MRA volumes of the StudyForrest~\cite{SF7TeslaDataset} dataset, with expert annotations from the SMILE-UHURA challenge~\cite{chatterjee2024smile}. The four annotated test volumes are held out from all training, validation and rule selection. A 5-fold cross-validation is performed on the remaining 14 volumes, with four folds of three volumes and one fold of two volumes; for each fold, a model is trained on the other four folds, and the held-out fold serves as validation set for checkpoint selection (lowest validation loss) and for calibrating the binarisation (Section~\ref{sec:binarisation}). The cross-validation folds are identical for all methods. 

Each method thus yields five models, and each model segments the four test volumes. Results are reported over the 15 segmentations of the three artefact-free test volumes (3 volumes $\times$ 5 folds) and the 5 segmentations of the test volume with wrap-around artefacts. These segmentations are not independent samples: the same volume appears in every fold. We therefore report the median and interquartile range (IQR) and do not compute confidence intervals or $p$-values.

Considering the aforementioned memory constraints, the large 3D MRA volume of dimensions 480x640x163 is divided into 3D patches of size 32x32x32 each. This is achieved with SRDataset~\cite{SRDataset}, a PyTorch dataset\footnote{\url{https://pytorch.org/docs/stable/data.html}} that builds a stride-based grid of patch coordinates when it is created and extracts the 3D patches from pre-loaded volumes. Each batch holds 15 patches, their coordinates in the volume and, for weak supervision, the corresponding patches of the MIP labels.

\subsubsection{Hyper-Parameters}
The hyper-parameters common to all experiments are listed in Table~\ref{tab:genHyperParams}.
\begin{table}[!htbp]
\centering
\begin{tabular}{lr}
\hline
Generic Hyper-Parameter & Value \\
\hline
\emph{Learning Rate} (lr) & 0.0001 \\ 
\emph{Number of Epochs} (num\_epochs) & 50 \\ 
\emph{Patch Size} & 32 \\ 
\emph{Batch Size} & 15 \\ 
Stride Dimensions & \\
\hspace{0.5cm} \emph{Depth} & 16 \\ 
\hspace{0.5cm} \emph{Width} & 28 \\ 
\hspace{0.5cm} \emph{Length} & 28 \\ 
\emph{Samples Per Epoch} & 8000 \\
\hline
\end{tabular}
\caption{Hyper-parameters common to all experiments; patch and stride settings follow~\cite{DS6,VSeg-MIP}.}
\label{tab:genHyperParams}
\end{table}

Stride dimensions (16, 28, 28) follow previous studies~\cite{DS6, VSeg-MIP} using the same dataset; of the resulting patches, 8,000 are randomly sampled per epoch. In the cross-validation annotations, the smallest vessels span 1--2 voxels (0.3--0.6~mm) and the 95th percentile of the vessel diameter is 11--18 voxels (3.3--5.4~mm) per volume; 99\% of the annotated voxels lie in vessels narrower than the 32-voxel patch. The batch size is 15.
\begin{figure}[!htbp]
\centering
\includegraphics[width=\columnwidth]{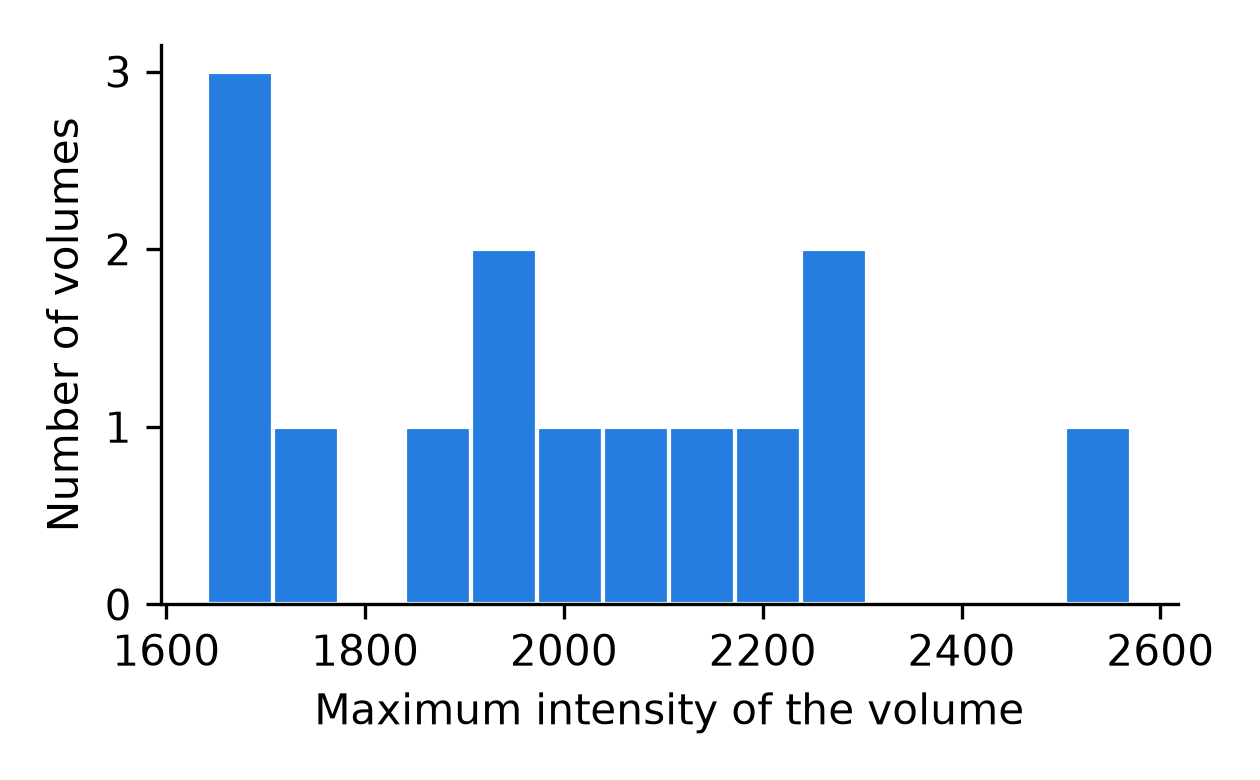}
\caption{Distribution of the maximum intensity of the 14 cross-validation volumes.}
\label{fig:maxValHist}
\end{figure}

Automatic mixed precision (AMP) in PyTorch, with dynamic loss scaling, was used, and gradients were clipped to a maximum norm of 1. Input intensities, which range from 0 to 2571 across the training set (Fig.~\ref{fig:maxValHist}), are normalised as described in Section~\ref{sec:norm}. In the MSS WNet mMIP runs, repeated gradient overflow drove the loss scale towards zero late in training; the checkpoint with the lowest validation loss (epochs 26--38) was used. In one of these folds the weights became non-finite at epoch 45; this fold was retrained from scratch with a lower bound of 1 on the loss scale. The retrained run completed without non-finite losses, and its lowest validation loss was again reached at epoch 29, so the selected model is essentially the same as before the failure (test Dice within 0.01).

\subsection{Evaluation Metrics}
\label{sec:metrics}
Each binary segmentation is compared with the fully annotated 3D manual label of the test volume using the following metrics, where $TP$, $FP$ and $FN$ denote the numbers of true-positive, false-positive and false-negative voxels.
\begin{itemize}
    \item \emph{Dice coefficient}: $2TP/(2TP+FP+FN)$, reported on a 0--100 scale.
    \item \emph{Area under the receiver operating characteristic (ROC) curve (AUC)}: for a binary segmentation, $\text{AUC} = (\text{TPR} + \text{TNR})/2$, where TPR and TNR are the true positive and true negative rates, as computed by EvaluateSegmentation\footnote{\url{https://github.com/Visceral-Project/EvaluateSegmentation}}.
    \item \emph{Sensitivity} (recall, true positive rate): $TP/(TP+FN)$, the fraction of the annotated vessel volume that is recovered.
    \item \emph{Precision}: $TP/(TP+FP)$, the fraction of the predicted vessel volume that is vessel.
    \item \emph{Mutual information (MI)}: $H(S_g) + H(S_p) - H(S_g, S_p)$, in bits, where $H$ is the entropy of the binary ground truth $S_g$ and prediction $S_p$.
    \item \emph{Recall by vessel diameter}: the diameter of every annotated vessel voxel is estimated as twice its Euclidean distance to the background of the ground truth, maximum-filtered over a $5\times5\times5$ neighbourhood. Recall is computed separately for small ($d \leq 2$ voxels, up to about 0.6~mm), medium ($2 < d \leq 4$) and large ($d > 4$) vessels.
\end{itemize}
Methods are compared on the median and IQR over segmentations. A method is called better than another only if its mean Dice over the four test volumes is higher in at least four of the five folds, and its mean Dice over the five folds is higher in at least three of the four test volumes; otherwise the two are reported as not distinguishable. This rule was fixed before the results were computed.

\section{Results}

\subsection{Unsupervised Methods}
\label{sec:res_unsup}
\begin{table*}[!htbp]
\centering
\begin{subtable}[t]{\textwidth}
\centering
\begin{adjustbox}{max width=\textwidth}\footnotesize%
\begin{tabular}{@{}lccccc@{}}
\toprule
\textbf{Method} & \textbf{Dice} & \textbf{AUC} & \textbf{Sensitivity} & \textbf{Precision} & \textbf{MI (bits)} \\ \midrule
UNet~\cite{VSeg-MIP} & 79.585 $\pm$ 0.092 & 0.84869 $\pm$ 0.00160 & 0.69762 $\pm$ 0.00648 & -- & -- \\
UNet MSS~\cite{VSeg-MIP} & 79.130 $\pm$ 0.085 & 0.86042 $\pm$ 0.00140 & 0.72123 $\pm$ 0.00569 & -- & -- \\
\midrule
Att.\ WNet Unsup, 3D cal. & 53.8 [49.5, 60.2] & 0.750 [0.732, 0.765] & 0.504 [0.469, 0.534] & 0.562 [0.528, 0.644] & 0.0277 [0.0250, 0.0344] \\
Att.\ WNet Unsup, 2D cal. & 54.2 [48.7, 60.3] & 0.763 [0.753, 0.788] & 0.531 [0.512, 0.581] & 0.503 [0.480, 0.595] & 0.0301 [0.0262, 0.0361] \\
MSS WNet Unsup, 3D cal. & \textbf{54.3 [50.4, 62.1]} & 0.762 [0.737, 0.797] & 0.528 [0.476, 0.599] & \textbf{0.615 [0.559, 0.707]} & \textbf{0.0308 [0.0265, 0.0354]} \\
MSS WNet Unsup, 2D cal. & 52.7 [42.8, 59.1] & \textbf{0.771 [0.711, 0.796]} & \textbf{0.547 [0.428, 0.598]} & 0.511 [0.412, 0.563] & 0.0282 [0.0211, 0.0351] \\
\bottomrule
\end{tabular}
\end{adjustbox}
\caption{Test volumes without wrap-around artefacts (3 volumes $\times$ 5 folds = 15 samples)}
\end{subtable}
\vspace*{3mm}
\begin{subtable}[t]{\textwidth}
\centering
\begin{adjustbox}{max width=\textwidth}\footnotesize%
\begin{tabular}{@{}lccccc@{}}
\toprule
\textbf{Method} & \textbf{Dice} & \textbf{AUC} & \textbf{Sensitivity} & \textbf{Precision} & \textbf{MI (bits)} \\ \midrule
UNet~\cite{VSeg-MIP} & 63.080 $\pm$ 0.109 & 0.73868 $\pm$ 0.00122 & 0.47775 $\pm$ 0.00499 & -- & -- \\
UNet MSS~\cite{VSeg-MIP} & 64.070 $\pm$ 0.048 & 0.74810 $\pm$ 0.00070 & 0.49677 $\pm$ 0.00285 & -- & -- \\
\midrule
Att.\ WNet Unsup, 3D cal. & 32.6 [31.9, 32.7] & 0.649 [0.647, 0.659] & 0.304 [0.301, 0.324] & 0.337 [0.310, 0.358] & 0.0136 [0.0134, 0.0148] \\
Att.\ WNet Unsup, 2D cal. & 32.7 [32.5, 33.1] & 0.660 [0.659, 0.661] & 0.327 [0.325, 0.329] & 0.329 [0.321, 0.336] & 0.0143 [0.0143, 0.0145] \\
MSS WNet Unsup, 3D cal. & \textbf{35.2 [34.3, 35.7]} & \textbf{0.665 [0.652, 0.669]} & \textbf{0.337 [0.309, 0.344]} & \textbf{0.375 [0.346, 0.381]} & \textbf{0.0158 [0.0144, 0.0160]} \\
MSS WNet Unsup, 2D cal. & 32.9 [31.5, 34.9] & 0.657 [0.657, 0.671] & 0.322 [0.321, 0.348] & 0.338 [0.309, 0.349] & 0.0142 [0.0137, 0.0158] \\
\bottomrule
\end{tabular}
\end{adjustbox}
\caption{Test volume with wrap-around artefacts (1 volume $\times$ 5 folds = 5 samples)}
\end{subtable}
\caption{Segmentation scores of the unsupervised methods against supervised baselines. 3D cal.: binarisation rule chosen on the 3D annotations of each fold's 2--3 validation volumes; 2D cal.: output channel chosen on the axial MIP annotations of the same volumes and threshold set by the expected vessel volume (Section~\ref{sec:binarisation}). Proposed methods: median [interquartile range] over samples (5 cross-validation folds $\times$ test volumes). Supervised baselines: values as reported in~\cite{VSeg-MIP} (median $\pm$ variance; same test volumes); precision and MI were not reported there. Bold: best median among the proposed methods. AUC: area under the receiver operating characteristic curve; MI: mutual information; MIP: maximum intensity projection; MSS: multi-scale supervision; Att.: Attention; cal.: calibration.}
\label{tab:unsup}
\end{table*}

On the three artefact-free test volumes, Attention WNet Unsup and MSS WNet Unsup reached a median Dice of 53.8 and 54.3 (Table~\ref{tab:unsup}), about 25 points below the supervised U-Net and UNet MSS reported for the same test volumes~\cite{VSeg-MIP} (79.6 and 79.1). Precision (0.56 and 0.62) is higher than sensitivity (0.50 and 0.53): most voxels labelled as vessel are vessel, but about half of the annotated vessel volume is missed. The two encoders were not distinguishable: MSS WNet had the higher fold mean in two of five folds and the higher volume mean in three of four test volumes. With 2D calibration, the medians were 54.2 (Attention WNet) and 52.7 (MSS WNet), and the encoders were again not distinguishable.

\subsection{Weakly Supervised Methods}
\label{sec:res_weak}
\begin{table*}[!htbp]
\centering
\begin{subtable}[t]{\textwidth}
\centering
\begin{adjustbox}{max width=\textwidth}\footnotesize%
\begin{tabular}{@{}lccccc@{}}
\toprule
\textbf{Method} & \textbf{Dice} & \textbf{AUC} & \textbf{Sensitivity} & \textbf{Precision} & \textbf{MI (bits)} \\ \midrule
UNet MSS~\cite{VSeg-MIP} & 79.130 $\pm$ 0.085 & 0.86042 $\pm$ 0.00140 & 0.72123 $\pm$ 0.00569 & -- & -- \\
UNet MSS MIP~\cite{VSeg-MIP} & 79.857 $\pm$ 0.080 & 0.86447 $\pm$ 0.00100 & 0.72939 $\pm$ 0.00403 & -- & -- \\
UNet MSS mMIP~\cite{VSeg-MIP} & 79.577 $\pm$ 0.136 & 0.86134 $\pm$ 0.00118 & 0.72413 $\pm$ 0.00474 & -- & -- \\
\midrule
Att.\ WNet MIP, 3D cal. & 60.6 [55.9, 63.8] & 0.797 [0.758, 0.826] & 0.598 [0.519, 0.655] & 0.617 [0.550, 0.714] & 0.0331 [0.0312, 0.0408] \\
Att.\ WNet MIP, 2D cal. & 64.7 [56.7, 65.1] & 0.805 [0.789, 0.830] & 0.613 [0.583, 0.665] & 0.600 [0.546, 0.640] & 0.0384 [0.0322, 0.0411] \\
Att.\ WNet mMIP, 3D cal. & 62.9 [56.4, 64.5] & \textbf{0.814 [0.772, 0.829]} & \textbf{0.635 [0.548, 0.662]} & 0.621 [0.552, 0.719] & 0.0355 [0.0311, 0.0412] \\
Att.\ WNet mMIP, 2D cal. & \textbf{65.1 [57.5, 65.6]} & 0.810 [0.799, 0.840] & 0.623 [0.602, 0.685] & 0.626 [0.558, 0.660] & \textbf{0.0402 [0.0328, 0.0420]} \\
MSS WNet MIP, 3D cal. & 60.9 [55.2, 64.6] & 0.794 [0.771, 0.831] & 0.592 [0.547, 0.666] & 0.634 [0.562, 0.701] & 0.0377 [0.0302, 0.0405] \\
MSS WNet MIP, 2D cal. & 56.9 [55.0, 64.4] & 0.803 [0.775, 0.815] & 0.609 [0.555, 0.634] & 0.576 [0.522, 0.626] & 0.0343 [0.0299, 0.0399] \\
MSS WNet mMIP, 3D cal. & 64.8 [56.9, 65.5] & 0.793 [0.785, 0.829] & 0.589 [0.573, 0.663] & \textbf{0.640 [0.578, 0.697]} & 0.0386 [0.0314, 0.0410] \\
MSS WNet mMIP, 2D cal. & 64.8 [56.6, 66.1] & 0.811 [0.797, 0.837] & 0.626 [0.600, 0.679] & 0.608 [0.551, 0.668] & 0.0394 [0.0320, 0.0421] \\
\bottomrule
\end{tabular}
\end{adjustbox}
\caption{Test volumes without wrap-around artefacts (3 volumes $\times$ 5 folds = 15 samples)}
\end{subtable}
\vspace*{3mm}
\begin{subtable}[t]{\textwidth}
\centering
\begin{adjustbox}{max width=\textwidth}\footnotesize%
\begin{tabular}{@{}lccccc@{}}
\toprule
\textbf{Method} & \textbf{Dice} & \textbf{AUC} & \textbf{Sensitivity} & \textbf{Precision} & \textbf{MI (bits)} \\ \midrule
UNet MSS~\cite{VSeg-MIP} & 64.070 $\pm$ 0.048 & 0.74810 $\pm$ 0.00070 & 0.49677 $\pm$ 0.00285 & -- & -- \\
UNet MSS MIP~\cite{VSeg-MIP} & 64.821 $\pm$ 0.040 & 0.76566 $\pm$ 0.00037 & 0.53248 $\pm$ 0.00152 & -- & -- \\
UNet MSS mMIP~\cite{VSeg-MIP} & 65.946 $\pm$ 0.084 & 0.77267 $\pm$ 0.00067 & 0.54650 $\pm$ 0.00271 & -- & -- \\
\midrule
Att.\ WNet MIP, 3D cal. & 35.0 [32.8, 35.8] & 0.673 [0.654, 0.698] & 0.354 [0.315, 0.407] & 0.341 [0.308, 0.362] & 0.0163 [0.0140, 0.0177] \\
Att.\ WNet MIP, 2D cal. & 35.9 [34.6, 36.0] & 0.674 [0.673, 0.676] & 0.355 [0.352, 0.360] & 0.347 [0.344, 0.362] & 0.0163 [0.0158, 0.0166] \\
Att.\ WNet mMIP, 3D cal. & 36.2 [34.3, 36.8] & 0.677 [0.666, 0.704] & 0.360 [0.340, 0.418] & 0.345 [0.327, 0.376] & 0.0169 [0.0153, 0.0185] \\
Att.\ WNet mMIP, 2D cal. & \textbf{37.0 [36.2, 37.0]} & \textbf{0.681 [0.673, 0.688]} & \textbf{0.368 [0.354, 0.382]} & \textbf{0.372 [0.354, 0.373]} & \textbf{0.0172 [0.0164, 0.0178]} \\
MSS WNet MIP, 3D cal. & 35.0 [32.6, 35.9] & 0.673 [0.648, 0.703] & 0.353 [0.304, 0.415] & 0.329 [0.325, 0.365] & 0.0163 [0.0133, 0.0183] \\
MSS WNet MIP, 2D cal. & 36.1 [33.3, 36.5] & 0.678 [0.666, 0.680] & 0.362 [0.340, 0.366] & 0.344 [0.326, 0.367] & 0.0168 [0.0149, 0.0171] \\
MSS WNet mMIP, 3D cal. & 35.7 [34.9, 36.1] & 0.674 [0.667, 0.675] & 0.355 [0.340, 0.356] & 0.359 [0.319, 0.365] & 0.0164 [0.0155, 0.0169] \\
MSS WNet mMIP, 2D cal. & 35.4 [35.2, 35.9] & 0.676 [0.672, 0.677] & 0.360 [0.350, 0.363] & 0.357 [0.344, 0.369] & 0.0162 [0.0161, 0.0162] \\
\bottomrule
\end{tabular}
\end{adjustbox}
\caption{Test volume with wrap-around artefacts (1 volume $\times$ 5 folds = 5 samples)}
\end{subtable}
\caption{Segmentation scores of the weakly supervised methods against supervised baselines. 3D cal.: binarisation rule chosen on the 3D annotations of each fold's 2--3 validation volumes; 2D cal.: output channel chosen on the axial MIP annotations of the same volumes and threshold set by the expected vessel volume (Section~\ref{sec:binarisation}). Proposed methods: median [interquartile range] over samples (5 cross-validation folds $\times$ test volumes). Supervised baselines: values as reported in~\cite{VSeg-MIP} (median $\pm$ variance; same test volumes); precision and MI were not reported there. Bold: best median among the proposed methods.}
\label{tab:weak}
\end{table*}

Adding the MIP loss raised the median Dice on the artefact-free volumes to 60.6 (Attention WNet MIP), 62.9 (Attention WNet mMIP), 60.9 (MSS WNet MIP) and 64.8 (MSS WNet mMIP) (Table~\ref{tab:weak}). For each encoder and MIP variant, the weakly supervised model was better than its unsupervised counterpart by the rule of Section~\ref{sec:metrics}: its fold mean was higher in at least four of five folds, and its volume mean was higher in all four test volumes. Per fold, the gain in mean Dice over all four test volumes ranged from $-1.2$ to $+17.1$, with a median of $+3.5$ to $+5.1$ across the four pairings. Sensitivity rose from 0.50--0.53 to 0.59--0.64, and the median precision on the artefact-free volumes did not fall (0.62--0.64 against 0.56--0.62).

Multi-axis MIP loss gave higher medians than single-axis MIP loss on the artefact-free volumes (62.9 against 60.6, and 64.8 against 60.9). By the rule of Section~\ref{sec:metrics}, it was better for both encoders (higher fold mean in at least four of five folds and higher volume mean in all four test volumes), but the size of the advantage differed: over all four test volumes, the median Dice rose by 3.0 points for MSS WNet and by only 0.2 points for Attention WNet. As in the unsupervised setting, the two encoders were not distinguishable. The supervised UNet MSS with MIP loss~\cite{VSeg-MIP} reaches 79.6--79.9 on the same test volumes, 15 to 19 points above the weakly supervised WNets. With 2D calibration, the weakly supervised models reached 64.7 (Attention WNet MIP), 65.1 (Attention WNet mMIP), 56.9 (MSS WNet MIP) and 64.8 (MSS WNet mMIP). Weak supervision was again better than unsupervised training for every pairing, and the multi-axis MIP loss was better than the single-axis loss for both encoders (by 2.9 and 4.6 points over all four test volumes). Attention WNet MIP was better than MSS WNet MIP (by 1.9 points), mainly because of one MSS WNet MIP fold in which the MIP annotations selected a different output channel; the other encoder comparisons were not distinguishable.

\begin{table*}[!htbp]
\centering
\begin{subtable}[t]{\textwidth}
\centering
\begin{adjustbox}{max width=\textwidth}\footnotesize%
\begin{tabular}{@{}lccc@{}}
\toprule
\textbf{Method} & \textbf{Recall $d\leq2$} & \textbf{Recall $2<d\leq4$} & \textbf{Recall $d>4$} \\ \midrule
Att.\ WNet Unsup & 0.065 [0.048, 0.078] & 0.387 [0.343, 0.456] & 0.604 [0.581, 0.695] \\
MSS WNet Unsup & 0.064 [0.047, 0.091] & 0.428 [0.344, 0.506] & 0.644 [0.582, 0.757] \\
Att.\ WNet MIP & 0.110 [0.058, 0.155] & 0.578 [0.434, 0.642] & 0.693 [0.650, 0.750] \\
Att.\ WNet mMIP & \textbf{0.121 [0.078, 0.149]} & \textbf{0.631 [0.476, 0.659]} & \textbf{0.714 [0.644, 0.747]} \\
MSS WNet MIP & 0.112 [0.083, 0.149] & 0.594 [0.497, 0.673] & 0.695 [0.607, 0.742] \\
MSS WNet mMIP & 0.106 [0.090, 0.126] & 0.584 [0.542, 0.662] & 0.665 [0.643, 0.755] \\
\bottomrule
\end{tabular}
\end{adjustbox}
\caption{Without wrap-around artefacts (15 samples)}
\end{subtable}
\caption{Recall by ground-truth vessel diameter $d$ (voxels; twice the Euclidean distance transform, max-filtered over $5^3$). 3D calibration. Median [interquartile range]. Bold: best median.}
\label{tab:diameter}
\end{table*}

The largest recall gain is for medium-sized vessels (Table~\ref{tab:diameter}): recall of vessels 2--4 voxels in diameter rose from 0.39--0.43 to 0.58--0.63, recall of vessels at most 2 voxels from 0.064--0.065 to 0.106--0.121 (large in relative but small in absolute terms), and recall of vessels wider than 4 voxels from 0.60--0.64 to 0.67--0.71. Thin vessels remain largely missed by all proposed methods.

\begin{figure*}[!tbp]
\centering
\includegraphics[width=\textwidth]{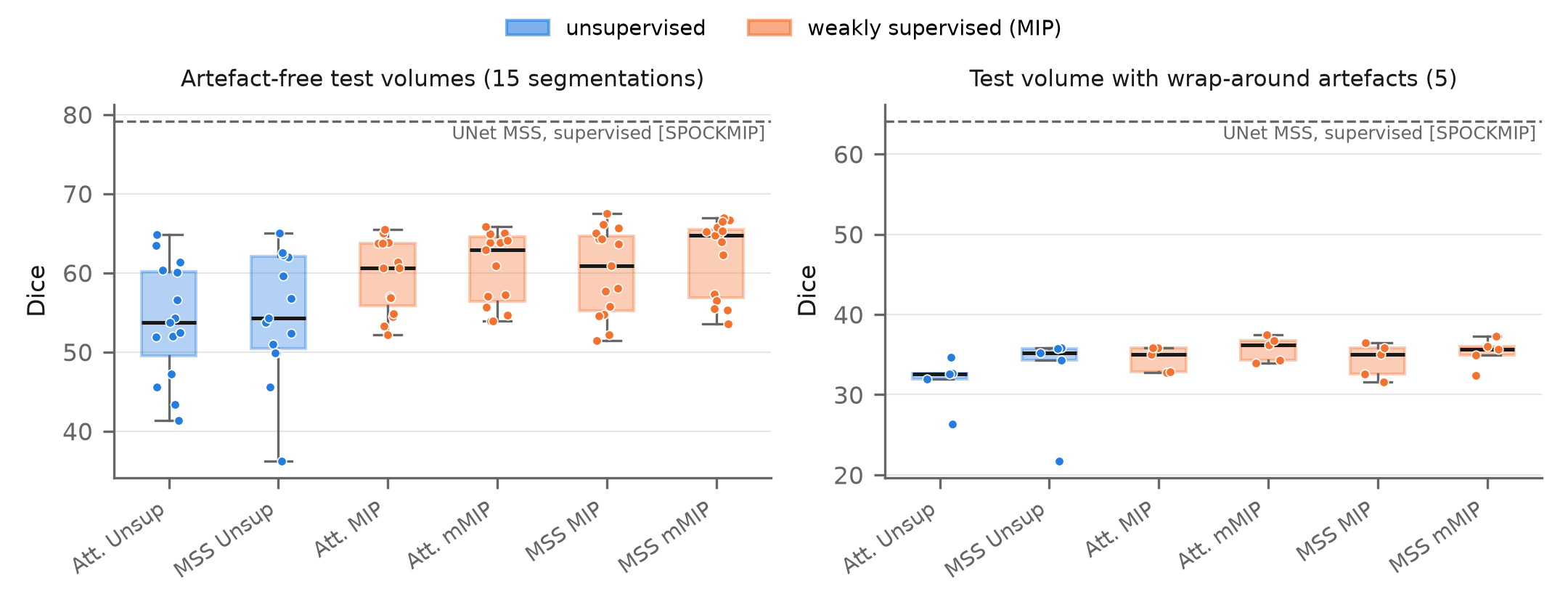}
\caption{Dice of the unsupervised (blue) and weakly supervised (orange) models with 3D calibration. Each point is one segmentation (one cross-validation fold applied to one test volume); boxes show the median and interquartile range (IQR), whiskers the range within 1.5 IQR. Dashed line: supervised UNet MSS as reported in~\cite{VSeg-MIP}.}
\label{fig:box}
\end{figure*}

\subsection{Qualitative Results}
\label{sec:res_qual}
\begin{figure*}[!tbp]
\centering
\includegraphics[width=\textwidth]{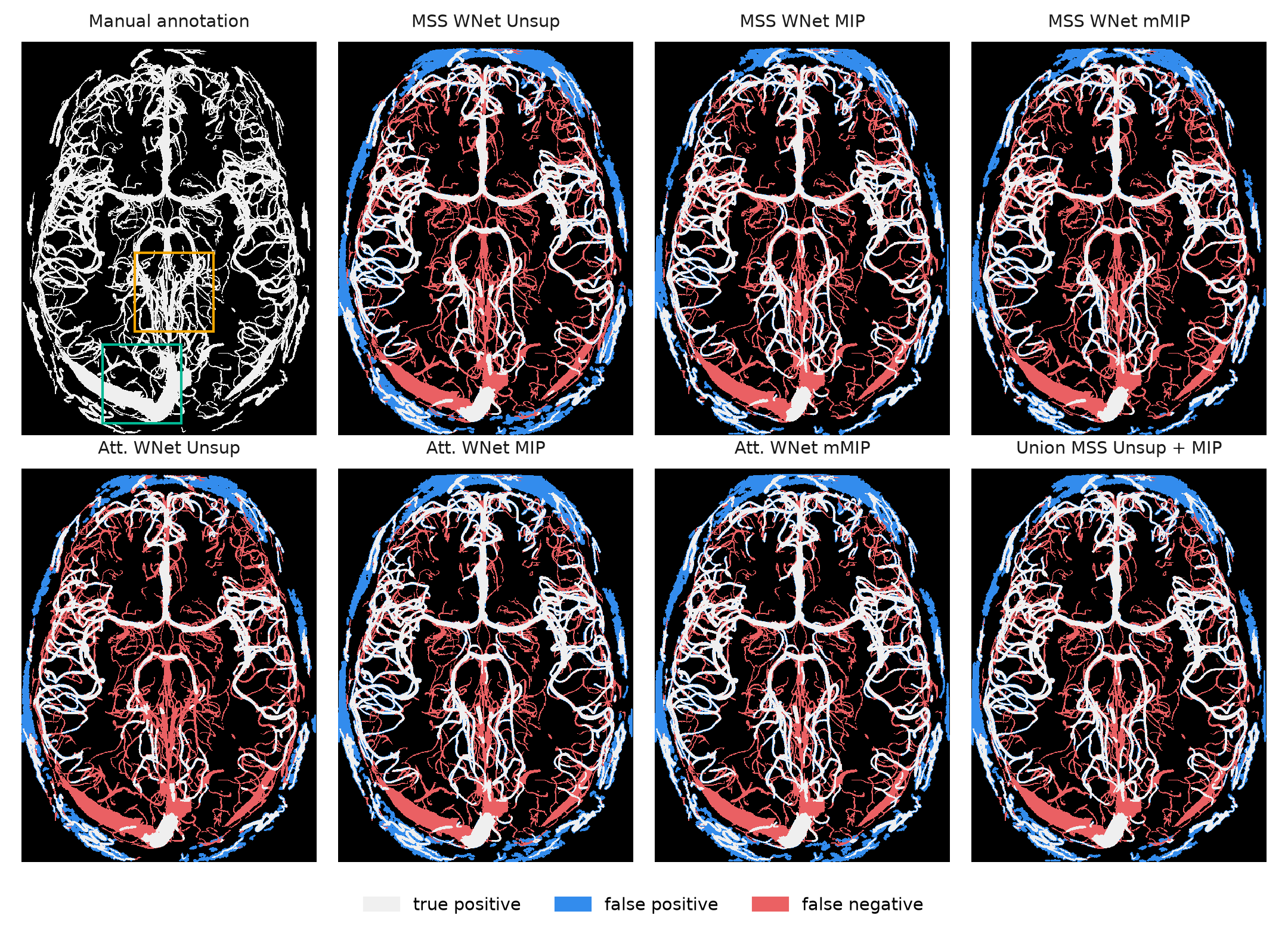}
\caption{Axial maximum intensity projections of the segmentations of one artefact-free test volume, overlaid on the manual annotation: true positives in light grey, false positives in blue, false negatives in red (along each projection ray, a true positive is shown if present, otherwise a false negative, otherwise a false positive). For each configuration, the model of the fold with the median Dice on this volume is shown; the union uses MSS WNet Unsup and MSS WNet MIP of the same fold. The boxes on the annotation mark the regions of Fig.~\ref{fig:qualzoom}.}
\label{fig:qualmip}
\end{figure*}
\begin{figure*}[!tbp]
\centering
\includegraphics[width=\textwidth]{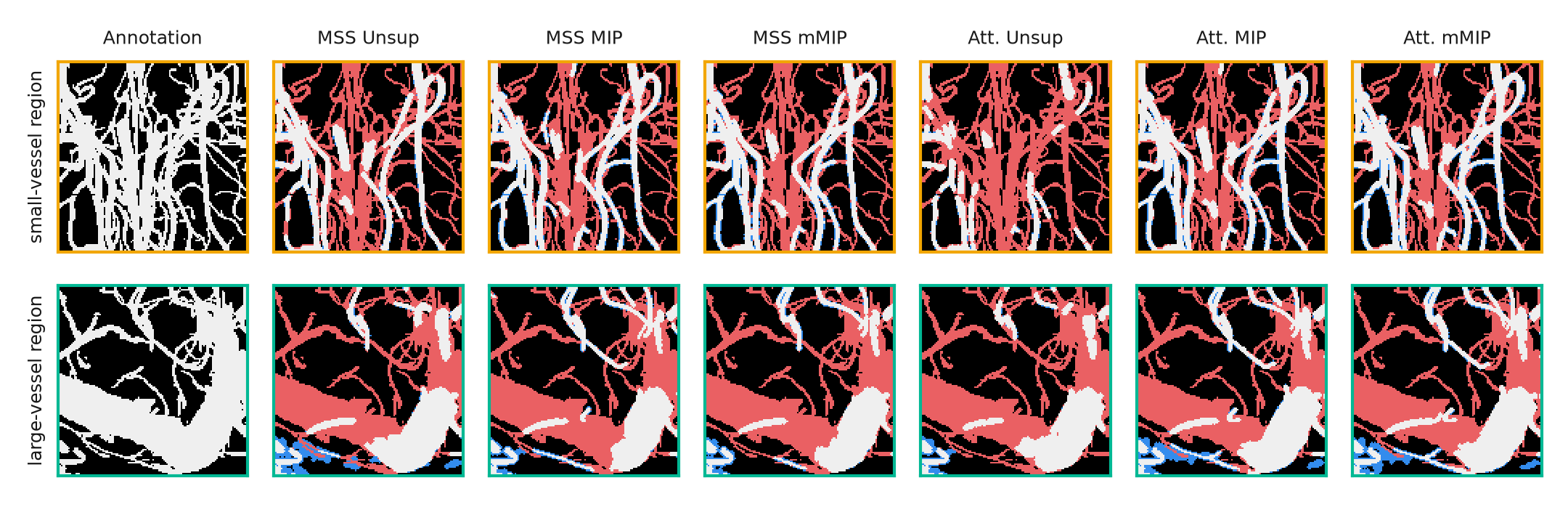}
\caption{Enlarged regions of Fig.~\ref{fig:qualmip} ($128\times128$ voxels). The regions were chosen on the manual annotation alone, as the windows containing the most small-vessel voxels (upper row, $d \leq 2$) and the most large-vessel voxels (lower row, $d > 4$). Colours as in Fig.~\ref{fig:qualmip}.}
\label{fig:qualzoom}
\end{figure*}

Figs.~\ref{fig:qualmip} and~\ref{fig:qualzoom} show the segmentations of one artefact-free test volume. All models recover the main arterial tree, including the circle of Willis, the middle cerebral arteries and the larger cortical branches. The weakly supervised models recover more of the medium-sized branches (Fig.~\ref{fig:qualzoom}, upper row), in line with Table~\ref{tab:diameter}. Most false positives lie outside the brain, along the scalp, where bright subcutaneous tissue resembles vessels in TOF-MRA. Over all models and folds, a median of 76\% of the false-positive voxels on the artefact-free volumes (92\% on the volume with WAA) lie outside a brain mask computed with HD-BET~\cite{HDBET}; restricting the segmentations to this mask would raise the median Dice from 60.2 to 62.7 on the artefact-free volumes and from 35.0 to 43.5 on the volume with WAA, although 5--14\% of the annotated vessel voxels also lie outside the mask. The largest false negatives are the large venous sinuses at the back of the head (Fig.~\ref{fig:qualzoom}, lower row), which no model segments fully, and the dense small vessels of the region marked in orange.

\subsection{Volume with Wrap-Around Artefacts}
\begin{figure}[!tbp]
\centering
\includegraphics[width=\columnwidth]{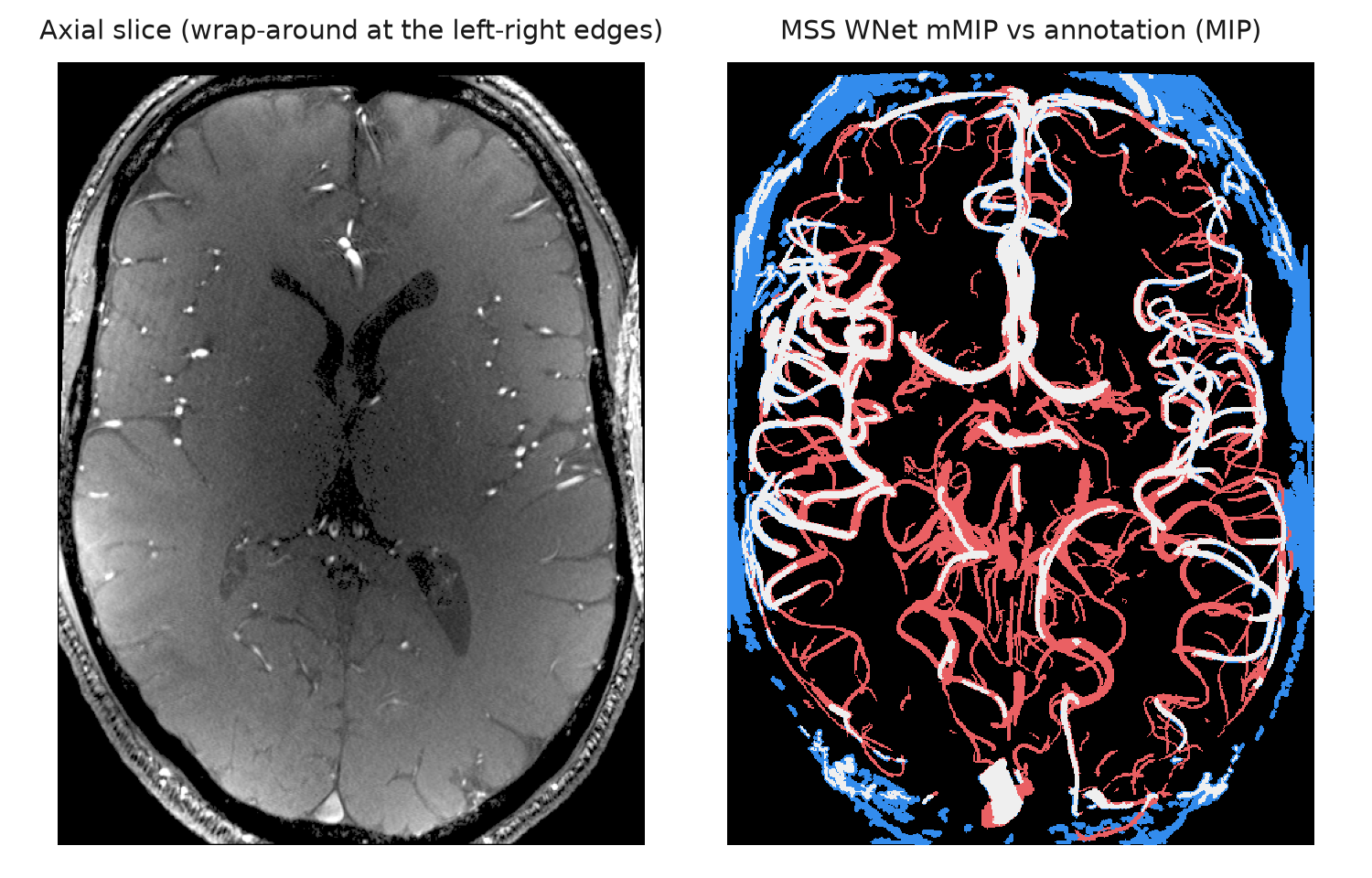}
\caption{Test volume with wrap-around artefacts. Left: axial slice; tissue beyond the field of view folds over at the left--right edges. Right: maximum intensity projection of the MSS WNet mMIP segmentation (fold with the median Dice on this volume) overlaid on the annotation; colours as in Fig.~\ref{fig:qualmip}.}
\label{fig:qualwaa}
\end{figure}

On the test volume with wrap-around artefacts, all methods scored lower: 32.6--35.2 for the unsupervised and 35.0--36.2 for the weakly supervised models (Tables~\ref{tab:unsup} and~\ref{tab:weak}). The supervised baselines also dropped, to 63.1--65.9~\cite{VSeg-MIP}, so the gap to supervised training widens to about 29--32 points. The advantage of weak supervision on this volume is small ($-0.2$ to $+3.6$ points). Fig.~\ref{fig:qualwaa} shows the artefact and a segmentation of this volume: false positives concentrate along both lateral edges of the field of view, where the wrapped scalp overlaps the head: over all models and folds, a median of 64\% of the false-positive voxels lie within 40 voxels of the left and right edges of the field of view, against 11--26\% on the artefact-free volumes.

\subsection{Binarisation with Different Amounts of Annotation}
\label{sec:res_labelfree}
\begin{table*}[!htbp]
\centering
\begin{subtable}[t]{\textwidth}
\centering
\begin{adjustbox}{max width=\textwidth}\footnotesize%
\begin{tabular}{@{}lcccc@{}}
\toprule
\textbf{Method} & \textbf{Label-free} & \textbf{MIP only (2D)} & \textbf{2D calibration} & \textbf{3D calibration} \\ \midrule
Att.\ WNet Unsup & 3.0 [2.8, 3.5] & 20.6 [17.0, 26.4] & 54.2 [48.7, 60.3] & 53.8 [49.5, 60.2] \\
MSS WNet Unsup & 0.2 [0.1, 0.4] & 21.1 [18.5, 29.7] & 52.7 [42.8, 59.1] & 54.3 [50.4, 62.1] \\
Att.\ WNet MIP & 2.9 [2.6, 3.4] & 40.9 [38.6, 47.0] & 64.7 [56.7, 65.1] & 60.6 [55.9, 63.8] \\
Att.\ WNet mMIP & 2.6 [2.5, 3.0] & 33.0 [30.0, 39.0] & 65.1 [57.5, 65.6] & 62.9 [56.4, 64.5] \\
MSS WNet MIP & 2.3 [2.1, 2.7] & 32.6 [30.4, 37.7] & 56.9 [55.0, 64.4] & 60.9 [55.2, 64.6] \\
MSS WNet mMIP & 2.3 [2.2, 2.6] & 31.7 [25.4, 40.2] & 64.8 [56.6, 66.1] & 64.8 [56.9, 65.5] \\
\bottomrule
\end{tabular}
\end{adjustbox}
\caption{Without wrap-around artefacts (15 samples)}
\end{subtable}
\vspace*{3mm}
\begin{subtable}[t]{\textwidth}
\centering
\begin{adjustbox}{max width=\textwidth}\footnotesize%
\begin{tabular}{@{}lcccc@{}}
\toprule
\textbf{Method} & \textbf{Label-free} & \textbf{MIP only (2D)} & \textbf{2D calibration} & \textbf{3D calibration} \\ \midrule
Att.\ WNet Unsup & 2.6 [2.6, 2.7] & 16.8 [16.8, 20.3] & 32.7 [32.5, 33.1] & 32.6 [31.9, 32.7] \\
MSS WNet Unsup & 0.1 [0.1, 0.2] & 17.7 [17.0, 18.3] & 32.9 [31.5, 34.9] & 35.2 [34.3, 35.7] \\
Att.\ WNet MIP & 2.6 [2.4, 2.7] & 30.4 [27.9, 30.6] & 35.9 [34.6, 36.0] & 35.0 [32.8, 35.8] \\
Att.\ WNet mMIP & 2.5 [2.4, 2.5] & 27.7 [23.4, 27.8] & 37.0 [36.2, 37.0] & 36.2 [34.3, 36.8] \\
MSS WNet MIP & 2.4 [2.2, 2.4] & 26.7 [24.1, 27.2] & 36.1 [33.3, 36.5] & 35.0 [32.6, 35.9] \\
MSS WNet mMIP & 2.4 [2.4, 2.5] & 24.1 [23.0, 28.6] & 35.4 [35.2, 35.9] & 35.7 [34.9, 36.1] \\
\bottomrule
\end{tabular}
\end{adjustbox}
\caption{With wrap-around artefacts (5 samples)}
\end{subtable}
\caption{Dice [interquartile range] of binarisation with increasing annotation. Label-free: no annotation after training. MIP only: rule chosen on the axial MIPs of the annotations of each fold's 2--3 validation volumes. 2D calibration: output channel and polarity from the MIP-only rule, threshold set so that the mask contains the median vessel fraction of the fold's training annotations. 3D calibration: rule chosen on the full 3D annotations of the validation volumes.}
\label{tab:labelfree}
\end{table*}

\begin{figure*}[!tbp]
\centering
\includegraphics[width=\textwidth]{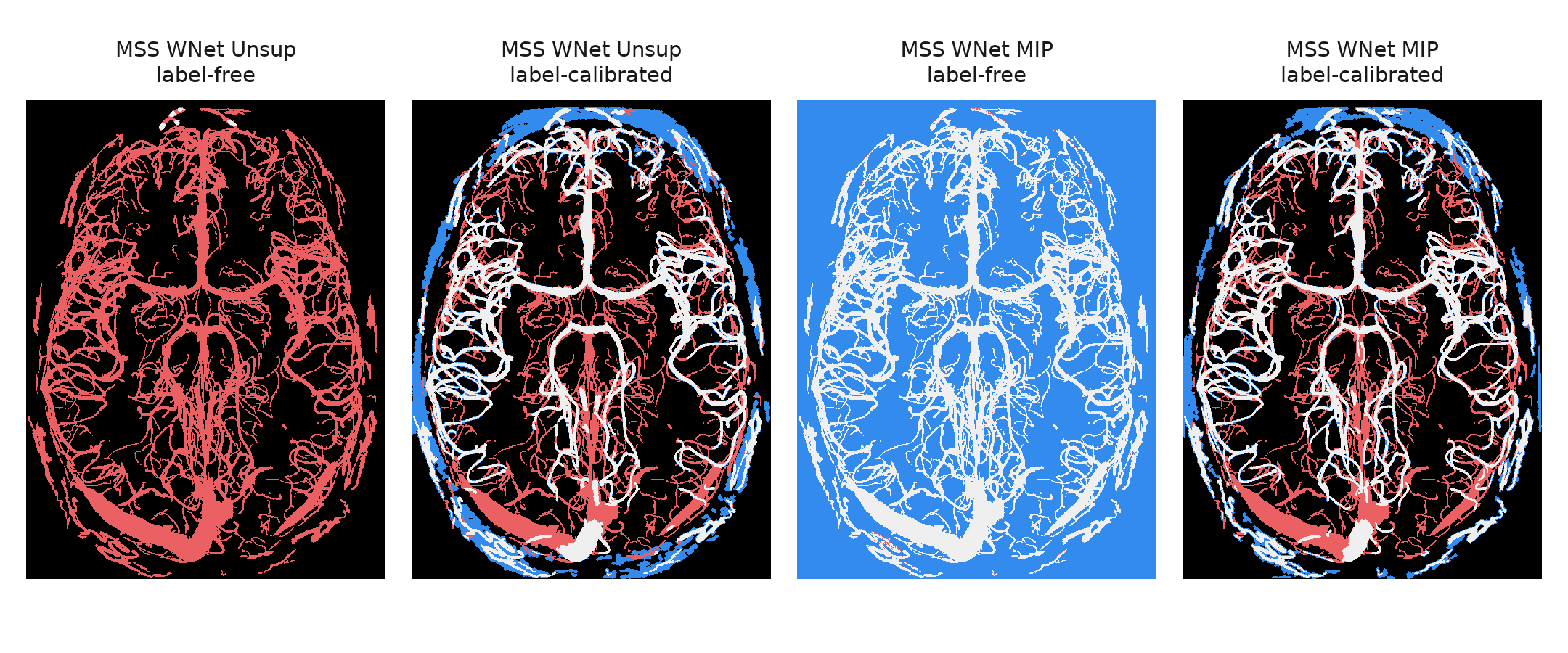}
\caption{Label-free binarisation versus 3D calibration for the same models and test volume as in Fig.~\ref{fig:qualmip}. For MSS WNet Unsup, the brightest arg-max cluster contains almost no vessel voxels (the annotation appears as false negatives); for MSS WNet MIP, Otsu thresholding of the single-channel map marks nearly the whole field of view. Colours as in Fig.~\ref{fig:qualmip}.}
\label{fig:quallabelfree}
\end{figure*}

Without annotation, binarisation failed for every model (Dice 0.1--3.0; Table~\ref{tab:labelfree}). For Attention WNet Unsup, the brightest arg-max cluster covered most of the head (sensitivity 0.999, precision 0.015); for MSS WNet Unsup it contained very few voxels (sensitivity 0.001). For the weakly supervised models, the single-channel map was high over most of the head, and Otsu's threshold kept most of the volume (sensitivity 0.92--1.00, precision 0.012--0.015). The vessel information is nevertheless present in the soft outputs: choosing the channel, polarity and quantile on the two to three annotated validation volumes of each fold gave the scores in Tables~\ref{tab:unsup} and~\ref{tab:weak}. Fig.~\ref{fig:quallabelfree} illustrates both failure modes.

Choosing the rule on the 2D MIP annotations of the validation volumes gave intermediate results: a median Dice of 20.6 and 21.1 for the unsupervised and 31.7--40.9 for the weakly supervised models on the artefact-free volumes (Table~\ref{tab:labelfree}). In 24 of 30 models, the MIP score selected the same output channel and polarity as the 3D calibration, but always a lower quantile (0.95--0.993, against 0.993--0.997 with 3D labels), so the masks were too large (sensitivity 0.80--0.91, precision 0.12--0.27). False positives that lie behind a true vessel along the projection ray do not change the projection, so the 2D score hardly penalises them. Averaging the score over the three axis-aligned projections raised the Dice to 27.6--46.4, still well below 3D calibration. Taking the channel from the MIP annotations but setting the threshold from the expected vessel volume (2D calibration) closed the gap: the median Dice was 54.2 and 52.7 for the unsupervised and 56.9--65.1 for the weakly supervised models on the artefact-free volumes, and 32.7--37.0 on the volume with WAA (Table~\ref{tab:labelfree}). By the rule of Section~\ref{sec:metrics}, this was not distinguishable from 3D calibration for five configurations and better for Attention WNet mMIP; the largest shortfall, for MSS WNet MIP (56.9 against 60.9), came from a different channel choice in some folds. Scaling the prior by 0.75 or 1.25 changed the median Dice by at most 2.7 points. The calibration volumes therefore needed no 3D annotation: their MIP annotations chose the output channel, and a single number, the typical vessel fraction (here taken from the training annotations), set the threshold.

\subsection{Composite Segmentation}
\label{sec:res_composite}
\begin{table*}[!htbp]
\centering
\begin{subtable}[t]{\textwidth}
\centering
\begin{adjustbox}{max width=\textwidth}\footnotesize%
\begin{tabular}{@{}lccccc@{}}
\toprule
\textbf{Method} & \textbf{Dice} & \textbf{Sensitivity} & \textbf{Precision} & \textbf{Recall $d\leq2$} & \textbf{Recall $d>4$} \\ \midrule
MSS WNet Unsup & 54.3 [50.4, 62.1] & 0.528 [0.476, 0.599] & 0.615 [0.559, 0.707] & 0.064 [0.047, 0.091] & 0.644 [0.582, 0.757] \\
MSS WNet MIP & 60.9 [55.2, 64.6] & 0.592 [0.547, 0.666] & 0.634 [0.562, 0.701] & 0.112 [0.083, 0.149] & 0.695 [0.607, 0.742] \\
\quad Diameter-gated composite & 53.7 [50.4, 59.0] & 0.533 [0.452, 0.573] & 0.609 [0.529, 0.688] & 0.089 [0.065, 0.128] & 0.651 [0.539, 0.699] \\
\quad Union & 57.1 [55.6, 65.0] & 0.653 [0.612, 0.725] & 0.550 [0.495, 0.627] & 0.130 [0.092, 0.161] & 0.733 [0.716, 0.845] \\
\midrule
Att.\ WNet Unsup & 53.8 [49.5, 60.2] & 0.504 [0.469, 0.534] & 0.562 [0.528, 0.644] & 0.065 [0.048, 0.078] & 0.604 [0.581, 0.695] \\
Att.\ WNet MIP & 60.6 [55.9, 63.8] & 0.598 [0.519, 0.655] & 0.617 [0.550, 0.714] & 0.110 [0.058, 0.155] & 0.693 [0.650, 0.750] \\
\quad Diameter-gated composite & 53.9 [49.2, 57.9] & 0.492 [0.444, 0.536] & 0.599 [0.516, 0.642] & 0.099 [0.054, 0.130] & 0.589 [0.540, 0.658] \\
\quad Union & 60.8 [53.9, 63.2] & 0.656 [0.603, 0.686] & 0.537 [0.478, 0.593] & 0.121 [0.085, 0.157] & 0.754 [0.722, 0.815] \\
\midrule
MSS WNet Unsup & 54.3 [50.4, 62.1] & 0.528 [0.476, 0.599] & 0.615 [0.559, 0.707] & 0.064 [0.047, 0.091] & 0.644 [0.582, 0.757] \\
MSS WNet mMIP & 64.8 [56.9, 65.5] & 0.589 [0.573, 0.663] & 0.640 [0.578, 0.697] & 0.106 [0.090, 0.126] & 0.665 [0.643, 0.755] \\
\quad Diameter-gated composite & 53.3 [50.9, 59.9] & 0.517 [0.444, 0.580] & 0.620 [0.547, 0.701] & 0.090 [0.073, 0.102] & 0.649 [0.535, 0.697] \\
\quad Union & 62.0 [55.3, 66.2] & 0.648 [0.602, 0.715] & 0.595 [0.505, 0.644] & 0.113 [0.103, 0.142] & 0.736 [0.682, 0.807] \\
\midrule
Att.\ WNet Unsup & 53.8 [49.5, 60.2] & 0.504 [0.469, 0.534] & 0.562 [0.528, 0.644] & 0.065 [0.048, 0.078] & 0.604 [0.581, 0.695] \\
Att.\ WNet mMIP & 62.9 [56.4, 64.5] & 0.635 [0.548, 0.662] & 0.621 [0.552, 0.719] & 0.121 [0.078, 0.149] & 0.714 [0.644, 0.747] \\
\quad Diameter-gated composite & 54.2 [49.7, 57.5] & 0.478 [0.463, 0.539] & 0.602 [0.517, 0.638] & 0.090 [0.072, 0.119] & 0.595 [0.538, 0.658] \\
\quad Union & 61.5 [54.4, 63.8] & 0.662 [0.622, 0.705] & 0.542 [0.482, 0.597] & 0.123 [0.091, 0.151] & 0.760 [0.742, 0.818] \\
\bottomrule
\end{tabular}
\end{adjustbox}
\caption{Without wrap-around artefacts (15 samples)}
\end{subtable}
\vspace*{3mm}
\begin{subtable}[t]{\textwidth}
\centering
\begin{adjustbox}{max width=\textwidth}\footnotesize%
\begin{tabular}{@{}lccccc@{}}
\toprule
\textbf{Method} & \textbf{Dice} & \textbf{Sensitivity} & \textbf{Precision} & \textbf{Recall $d\leq2$} & \textbf{Recall $d>4$} \\ \midrule
MSS WNet Unsup & 35.2 [34.3, 35.7] & 0.337 [0.309, 0.344] & 0.375 [0.346, 0.381] & 0.111 [0.095, 0.117] & 0.361 [0.310, 0.373] \\
MSS WNet MIP & 35.0 [32.6, 35.9] & 0.353 [0.304, 0.415] & 0.329 [0.325, 0.365] & 0.142 [0.141, 0.158] & 0.353 [0.289, 0.424] \\
\quad Diameter-gated composite & 31.5 [29.9, 33.8] & 0.336 [0.301, 0.363] & 0.316 [0.296, 0.338] & 0.119 [0.094, 0.124] & 0.333 [0.321, 0.389] \\
\quad Union & 34.6 [34.2, 35.5] & 0.408 [0.393, 0.426] & 0.303 [0.291, 0.336] & 0.156 [0.142, 0.167] & 0.427 [0.400, 0.427] \\
\midrule
Att.\ WNet Unsup & 32.6 [31.9, 32.7] & 0.304 [0.301, 0.324] & 0.337 [0.310, 0.358] & 0.095 [0.092, 0.098] & 0.333 [0.318, 0.350] \\
Att.\ WNet MIP & 35.0 [32.8, 35.8] & 0.354 [0.315, 0.407] & 0.341 [0.308, 0.362] & 0.159 [0.113, 0.177] & 0.354 [0.351, 0.408] \\
\quad Diameter-gated composite & 30.1 [29.0, 32.9] & 0.290 [0.273, 0.318] & 0.312 [0.290, 0.335] & 0.118 [0.100, 0.135] & 0.308 [0.303, 0.327] \\
\quad Union & 35.0 [33.9, 35.6] & 0.426 [0.370, 0.436] & 0.305 [0.302, 0.310] & 0.164 [0.145, 0.178] & 0.444 [0.405, 0.445] \\
\midrule
MSS WNet Unsup & 35.2 [34.3, 35.7] & 0.337 [0.309, 0.344] & 0.375 [0.346, 0.381] & 0.111 [0.095, 0.117] & 0.361 [0.310, 0.373] \\
MSS WNet mMIP & 35.7 [34.9, 36.1] & 0.355 [0.340, 0.356] & 0.359 [0.319, 0.365] & 0.143 [0.139, 0.158] & 0.348 [0.331, 0.358] \\
\quad Diameter-gated composite & 32.9 [31.1, 33.0] & 0.334 [0.299, 0.360] & 0.324 [0.303, 0.363] & 0.105 [0.096, 0.123] & 0.330 [0.320, 0.382] \\
\quad Union & 35.1 [34.6, 35.6] & 0.395 [0.370, 0.397] & 0.325 [0.304, 0.336] & 0.151 [0.144, 0.159] & 0.404 [0.365, 0.416] \\
\midrule
Att.\ WNet Unsup & 32.6 [31.9, 32.7] & 0.304 [0.301, 0.324] & 0.337 [0.310, 0.358] & 0.095 [0.092, 0.098] & 0.333 [0.318, 0.350] \\
Att.\ WNet mMIP & 36.2 [34.3, 36.8] & 0.360 [0.340, 0.418] & 0.345 [0.327, 0.376] & 0.140 [0.138, 0.174] & 0.365 [0.344, 0.421] \\
\quad Diameter-gated composite & 30.8 [30.1, 33.4] & 0.298 [0.284, 0.314] & 0.318 [0.317, 0.320] & 0.110 [0.099, 0.112] & 0.319 [0.295, 0.323] \\
\quad Union & 36.1 [34.9, 36.4] & 0.425 [0.408, 0.446] & 0.311 [0.308, 0.313] & 0.146 [0.143, 0.174] & 0.445 [0.432, 0.458] \\
\bottomrule
\end{tabular}
\end{adjustbox}
\caption{With wrap-around artefacts (5 samples)}
\end{subtable}
\caption{Composite segmentation: unsupervised and weakly supervised masks fused by vessel diameter ($d>2$ voxels from the unsupervised mask, $d\leq2$ from the weakly supervised mask) or by plain union. Components use 3D calibration. Median [interquartile range].}
\label{tab:composite}
\end{table*}

The diameter-gated composite of MSS WNet Unsup and MSS WNet MIP reached a median Dice of 53.7 on the artefact-free volumes, below MSS WNet MIP alone (60.9; Table~\ref{tab:composite}). The plain union reached 57.1, with higher sensitivity (0.653 against 0.592) and large-vessel recall (0.733 against 0.695) but lower precision (0.550 against 0.634). The other pairings behaved alike: no fusion exceeded the better of its two components by more than 0.2 Dice, on the artefact-free volumes or on the volume with WAA.

\subsection{Intensity Pre-Threshold}
\label{sec:res_prethreshold}
\begin{table*}[!htbp]
\centering
\begin{subtable}[t]{\textwidth}
\centering
\begin{adjustbox}{max width=\textwidth}\footnotesize%
\begin{tabular}{@{}lccccc@{}}
\toprule
\textbf{Method} & \textbf{Dice} & \textbf{Sensitivity} & \textbf{Precision} & \textbf{Recall $d\leq2$} & \textbf{Recall $d>4$} \\ \midrule
Att.\ WNet Unsup, 3\% & 53.8 [49.5, 60.2] & 0.504 [0.469, 0.534] & 0.562 [0.528, 0.644] & 0.065 [0.048, 0.078] & 0.604 [0.581, 0.695] \\
Att.\ WNet Unsup, 5\% & 52.0 [48.5, 56.7] & 0.474 [0.405, 0.542] & 0.587 [0.529, 0.676] & 0.038 [0.029, 0.062] & 0.640 [0.584, 0.739] \\
Att.\ WNet Unsup, 7\% & 46.2 [41.1, 49.2] & 0.356 [0.317, 0.403] & 0.614 [0.586, 0.657] & 0.015 [0.008, 0.041] & 0.494 [0.457, 0.557] \\
MSS WNet Unsup, 3\% & 54.3 [50.4, 62.1] & 0.528 [0.476, 0.599] & 0.615 [0.559, 0.707] & 0.064 [0.047, 0.091] & 0.644 [0.582, 0.757] \\
MSS WNet Unsup, 5\% & 54.4 [49.4, 61.9] & 0.491 [0.389, 0.611] & 0.655 [0.563, 0.683] & 0.052 [0.026, 0.095] & 0.649 [0.517, 0.726] \\
MSS WNet Unsup, 7\% & 51.6 [49.3, 55.9] & 0.435 [0.370, 0.535] & 0.659 [0.560, 0.772] & 0.029 [0.014, 0.043] & 0.694 [0.545, 0.734] \\
\bottomrule
\end{tabular}
\end{adjustbox}
\caption{Without wrap-around artefacts (15 samples)}
\end{subtable}
\vspace*{3mm}
\begin{subtable}[t]{\textwidth}
\centering
\begin{adjustbox}{max width=\textwidth}\footnotesize%
\begin{tabular}{@{}lccccc@{}}
\toprule
\textbf{Method} & \textbf{Dice} & \textbf{Sensitivity} & \textbf{Precision} & \textbf{Recall $d\leq2$} & \textbf{Recall $d>4$} \\ \midrule
Att.\ WNet Unsup, 3\% & 32.6 [31.9, 32.7] & 0.304 [0.301, 0.324] & 0.337 [0.310, 0.358] & 0.095 [0.092, 0.098] & 0.333 [0.318, 0.350] \\
Att.\ WNet Unsup, 5\% & 28.1 [27.0, 29.3] & 0.268 [0.255, 0.286] & 0.316 [0.273, 0.325] & 0.084 [0.071, 0.085] & 0.310 [0.264, 0.318] \\
Att.\ WNet Unsup, 7\% & 19.9 [18.9, 25.3] & 0.166 [0.151, 0.237] & 0.268 [0.249, 0.271] & 0.039 [0.031, 0.083] & 0.197 [0.180, 0.256] \\
MSS WNet Unsup, 3\% & 35.2 [34.3, 35.7] & 0.337 [0.309, 0.344] & 0.375 [0.346, 0.381] & 0.111 [0.095, 0.117] & 0.361 [0.310, 0.373] \\
MSS WNet Unsup, 5\% & 32.9 [30.3, 33.5] & 0.290 [0.231, 0.305] & 0.357 [0.316, 0.397] & 0.086 [0.074, 0.126] & 0.288 [0.251, 0.336] \\
MSS WNet Unsup, 7\% & 26.5 [26.1, 27.3] & 0.210 [0.201, 0.275] & 0.329 [0.328, 0.388] & 0.064 [0.056, 0.070] & 0.238 [0.236, 0.332] \\
\bottomrule
\end{tabular}
\end{adjustbox}
\caption{With wrap-around artefacts (5 samples)}
\end{subtable}
\caption{Effect of the histogram pre-threshold (3\%, 5\%, 7\%) used for training and inference of the unsupervised methods. 3D calibration. Median [interquartile range].}
\label{tab:prethreshold}
\end{table*}

Table~\ref{tab:prethreshold} reports the unsupervised models trained and tested with each pre-threshold level; 3\% is used for all other results, as fixed before this comparison. Raising the pre-threshold did not improve either unsupervised model. On the artefact-free volumes, MSS WNet Unsup scored a median Dice of 54.3, 54.4 and 51.6 at 3\%, 5\% and 7\%, and Attention WNet Unsup 53.8, 52.0 and 46.2; on the volume with WAA both fell (MSS WNet: 35.2, 32.9 and 26.5; Attention WNet: 32.6, 28.1 and 19.9). By the rule of Section~\ref{sec:metrics}, 7\% was worse than 3\% for Attention WNet Unsup (lower fold mean in four of five folds and lower volume mean in all four test volumes); the other comparisons with 3\% were not distinguishable. Higher thresholds raised precision (MSS WNet 0.615 to 0.659, Attention WNet 0.562 to 0.614 at 7\%) and removed thin vessels: recall of vessels at most 2 voxels in diameter fell from 0.064 to 0.029 (MSS WNet) and from 0.065 to 0.015 (Attention WNet) at 7\%. Recall of vessels wider than 4 voxels rose for MSS WNet (0.644 to 0.694 at 7\%) but fell for Attention WNet at 7\% (0.604 to 0.494). This does not support a higher threshold. With label-free binarisation, higher thresholds helped somewhat (MSS WNet: 0.2, 0.1 and 27.0; Attention WNet: 3.0, 8.2 and 7.0): removing more background left the brightest cluster closer to the vessels, but the results varied widely between folds.

\section{Discussion}
\subsection{Hyper-parameter Selection}

The hyper-parameters of the weakly supervised experiments are listed in Table~\ref{tab:WeakSupHyperParams}. The number of classes is $K = 5$ in all experiments.    
\begin{table}[!htbp]
\centering
\begin{adjustbox}{max width=\columnwidth}
\begin{tabular}{lr}
\hline
Hyper-Parameter & Value \\
\hline
\emph{Number of Classes (K)} & 5 \\ 
Single Axis MIP Loss Parameters & \\
\hspace{0.5cm} \emph{Axis of Maximum Intensity Projection (MIP)} & z-axis \\ 
Multi-axial MIP Loss Parameters & \\
\hspace{0.5cm} \emph{Number of Axes} & 3 \\ 
\hspace{0.5cm} \emph{Axis Coefficient ($\gamma$)} & 0.33 \\
Loss Coefficients & \\
\hspace{0.5cm} \emph{MIP-Loss Coefficient ($\alpha$)} & 0.1 \\
\hspace{0.5cm} \emph{Reconstruction Loss Coefficient ($\beta$)} & 1.0 \\
\hline
\end{tabular}
\end{adjustbox}
\caption{Additional hyper-parameters of the weakly supervised experiments.}
\label{tab:WeakSupHyperParams}
\end{table}

For weakly supervised experiments (Table~\ref{tab:WeakSupHyperParams}), the z-axis is used for single-axis MIP-Loss, as it reveals the greatest proportion of the vasculature. Multi-axial MIP-Loss employs all three principal axes with equal weights ($\gamma = 0.33$), following~\cite{VSeg-MIP}. The loss coefficients are $\alpha = 0.1$ for MIP-Loss and $\beta = 1.0$ for the reconstruction loss.

\subsection{Effect of MIP-Based Weak Supervision}
\label{sec:mip_effect}
MIP supervision improved on unsupervised training in every encoder and MIP variant, in at least four of five folds and in every test volume. The recall gain was largest for medium-sized vessels, and the median precision on the artefact-free volumes did not fall. This agrees with the motivation of the MIP loss: projections of the annotation tell the network where vessels lie in two of three dimensions, information that the unsupervised losses, a spatial cohesion term and a reconstruction loss, do not provide.

The MIP loss leaves the depth of a vessel along each projection ray undetermined. At 0.3~mm resolution, a single MIP pixel may correspond to several vessels at different depths, and the loss cannot assign credit to the correct voxel in the column. The single-channel map that the MIP loss acts on reflects this: it is high over large parts of the head, and Otsu thresholding of it fails (Section~\ref{sec:res_labelfree}). The softmax channels of the same models, however, separate vessels better than those of the unsupervised models once a threshold is calibrated. The projection labels therefore improve the learned representation without producing a directly usable vessel probability. Multi-axis projections, which constrain depth from three directions, were better than a single axis for both encoders, clearly for MSS WNet (3.0 points) and marginally for Attention WNet (0.2 points).

On the volume with wrap-around artefacts, all methods, including the supervised baselines, scored lower; with a single such volume, the effect of the artefact cannot be separated from other properties of that scan.

\subsection{Annotation Needed at Inference}
The unsupervised WNet learns a clustering of the volume without labels, but none of its clusters is a vessel segmentation on its own: on the validation volumes, the best of the five arg-max clusters reached a median Dice of only 3.2 (Attention WNet) and 7.4 (MSS WNet), and the brightest cluster was either nearly the whole head or nearly empty. A threshold on one soft channel, chosen on two or three annotated volumes, recovers the vessels. The same holds for the weakly supervised models. A higher pre-threshold (Section~\ref{sec:res_prethreshold}) made the label-free rule partly work for MSS WNet (median Dice 27.0 at 7\%), but at the cost of thin vessels and of calibrated performance. With 3D calibration, DILITHIUM needs MIP labels of the training volumes (for the weakly supervised pipeline) and two to three fully annotated volumes for calibration, whereas supervised training needs a full 3D annotation of every training volume. In this study the MIP labels were projections of 3D annotations; the time needed to annotate projections directly was not measured. 2D MIP annotations of the calibration volumes, which the weakly supervised pipeline needs anyway, identified the right output channel in 24 of 30 models but favoured too low a threshold, because a projection cannot reveal false positives hidden behind true vessels. Adding a single prior number, the expected vessel volume fraction, removed this problem: the result was not distinguishable from 3D calibration in five of six models (Section~\ref{sec:res_labelfree}), so both pipelines can be calibrated with 2D annotations only. The prior was taken from the annotations of the training volumes here; on other data it would have to come from comparable annotated scans.

\subsection{Fusion of Unsupervised and Weakly Supervised Outputs}
Fusion by vessel diameter assumes that the two pipelines have complementary strengths. In our results they do not: the weakly supervised models had higher recall than the unsupervised ones for every diameter range and similar or higher precision. The diameter-gated composite therefore replaces the large-vessel voxels of the weakly supervised mask with those of the unsupervised mask, which are no more accurate, and the union trades precision for recall. Neither improved on the weakly supervised model alone.

\subsection{Encoder Architecture}
With 3D calibration, Attention WNet and MSS WNet were not distinguishable in either pipeline; with 2D calibration, Attention WNet MIP was better than MSS WNet MIP because of the channel chosen in one fold, and the other encoder comparisons were not distinguishable. Differences between their medians (0.5 points unsupervised, up to 1.9 points weakly supervised) are smaller than the spread between folds.

\subsection{Limitations and Future Directions}
\textit{Dataset scale.} Only 18 annotated volumes were available: 14 for cross-validation and four for testing, one of which has wrap-around artefacts. The 15 segmentations of the artefact-free volumes come from three volumes, so they are not independent; we report medians, interquartile ranges and consistency across folds and volumes instead of significance tests.

\textit{Single dataset.} The evaluation rests on one 7T dataset. Generalisation to other 7T acquisitions, other scanners or 3T data is untested.

\textit{Supervised baselines.} Baseline values are taken from~\cite{VSeg-MIP}, which uses the same test volumes and a 5-fold cross-validation on the same 14 volumes, but its own training and post-processing code, and reports median $\pm$ variance. They indicate the level reached with full annotation rather than a matched comparison.

\textit{Calibration.} Both calibrations use two to three annotated volumes per fold (3D annotations, or 2D MIP annotations plus a vessel-volume prior taken from the training annotations). Both were evaluated on one dataset; how well the vessel-volume prior transfers to scans with different coverage is untested.

\textit{Training stability.} Mixed-precision training of MSS WNet mMIP repeatedly overflowed late in training. One fold diverged and was retrained with a bounded loss scale, which selected the same checkpoint; in all five folds the selected checkpoint comes from epochs 26--38, so later epochs contributed nothing for this configuration.

\textit{Absent comparisons with alternative unsupervised methods.} No comparison against contrastive, variational or other self-supervised segmentation approaches was performed.

\textit{Towards clinical use.} This study did not include scans from patients with vascular pathology, so the effect of stenoses or aneurysms on the unsupervised and weakly supervised models is unknown. Three further steps follow from the results: measuring the time needed to annotate MIPs directly, to quantify the actual saving; adding skull stripping to the pipeline, given that most false positives lie outside the brain; and testing whether the soft network outputs, which were only thresholded here, can serve as a voxel-wise confidence measure to flag unreliable regions for review.

\section{Conclusion}
DILITHIUM shows that vessel segmentation in 7T TOF-MRA can be learnt with much weaker supervision than full 3D annotation. Unsupervised WNets trained with a soft normalised cut loss segment a substantial part of the vasculature (median Dice about 54 on artefact-free volumes); 2D MIP labels raise this to 61--65, in at least four of five folds and in every test volume, mainly by recovering medium-sized vessels, and so close 7 to 10 of the 25 Dice points to full supervision. Turning the network outputs into masks also works without 3D labels: an output channel chosen on MIP annotations and a threshold set by the expected vessel volume were not distinguishable from 3D calibration for five of six models, whereas label-free binarisation failed. Most of the remaining false positives lie outside the brain, so a brain mask is a simple next step (median Dice 60.2 to 62.7 on the artefact-free volumes). Fusing the two pipelines by vessel diameter brought no gain, and fully supervised training remains 15--25 points ahead. Whether directly annotated projections bring the expected saving in annotation time remains to be measured. Because the results are reported with their consistency across folds and test volumes and with their failure modes, and because the code and all 30 trained models are public, they can be checked independently, and the pipelines can be applied and recalibrated on other data.

\section*{Ethics Statement}
\noindent This study is a secondary analysis of publicly available, anonymised data from the StudyForrest project~\cite{SF7TeslaDataset}. Acquisition of the original data was approved by the Ethics Committee of the Otto-von-Guericke University Magdeburg, Germany, and all participants gave written informed consent, including consent to the public release of their anonymised data, as reported in the original publications. No new data were acquired for the present work, and all procedures were performed in compliance with relevant laws and institutional guidelines and with the Declaration of Helsinki.

\section*{Data Availability Statement}
\label{sec:availability}
\noindent The StudyForrest dataset is publicly available at \url{https://studyforrest.org}. The SMILE-UHURA vessel annotations are described in~\cite{chatterjee2024smile}; the training and validation annotations are available at~\url{https://www.synapse.org/uhura} after joining the challenge, and the test annotations on request. The trained models (six configurations, one model per cross-validation fold, each with its binarisation rules) are available in the Hugging Face collection~\url{https://huggingface.co/collections/soumickmj/dilithium-3d-vessel-segmentation-in-7t-tof-mra}.

\section*{Code Availability}
\noindent The code used for this study, including training, inference, calibration of the binarisation and evaluation, together with step-by-step instructions for applying the trained models to new data and for training them, is available at~\url{https://github.com/soumickmj/DILITHIUM}.

\section*{Author Contributions}
\noindent \textbf{C.R.}: methodology, software, formal analysis, investigation, visualisation, writing---original draft preparation. \textbf{H.M.}: resources, data curation, writing---review and editing. \textbf{O.S.}: resources, writing---review and editing. \textbf{A.N.}: supervision, writing---review and editing. \textbf{S.C.}: conceptualisation, methodology, formal analysis, investigation, validation, writing---review and editing, visualisation, supervision, project administration. All authors have read and agreed to the published version of the manuscript.

\section*{Acknowledgments}
\noindent During the preparation of this work, the authors used Claude (Anthropic; Claude Opus 5.5, accessed through Claude Code) to assist with polishing and bug-fixing code, language editing, and the creation of the \LaTeX{} source code of the TikZ vector figures, Figures~\ref{fig:AttWNet}, \ref{fig:MSSWNet}, \ref{fig:UnsupPipeline} and~\ref{fig:WeakSupPipeline}. All reported scores were computed using the publicly available code (see Code Availability) from the outputs of the trained networks (publicly available weights; see Data Availability); the tool was not used to generate or alter data or images. After using this tool, the authors reviewed and edited the content as needed and take full responsibility for the content of the published article.

\section*{Conflicts of Interest}
\noindent The authors declare no conflicts of interest.

\FloatBarrier  
\bibliography{mybibfile}

\end{document}